\documentclass[aps,prl,twocolumn,nofootinbib,superscriptaddress,preprintnumbers,longbibliography,nobibnotes]{revtex4-2}
\usepackage[dvipsnames]{xcolor}
\usepackage{graphicx,color,amsmath,amssymb,flushend,bm,mathrsfs,comment}
\definecolor{linkcolor}{rgb}{0.0, 0.28, 0.67}

\usepackage[
   colorlinks=true,
    urlcolor=linkcolor,
   anchorcolor=linkcolor,
    citecolor=linkcolor,
    filecolor=linkcolor,
    linkcolor=linkcolor,
    menucolor=linkcolor,
    linktocpage=true,
    pdfproducer=medialab,
    pdfa=true
]{hyperref}

\usepackage[capitalise]{cleveref}
\usepackage{tikz}
\usepackage{ulem}

\usepackage[all]{hypcap}
\usepackage{titletoc}

\titlecontents{suppsection}[0pt]
  {\addvspace{1em plus 1pt}\hypersetup{linkcolor=black}}
  {\thecontentslabel.\quad}{}
  {\hfill{\hypersetup{linkcolor=linkcolor}\contentspage}}

\usepackage{amsmath}
\usepackage{physics}
\usepackage{simpler-wick}
\usepackage{amsfonts}
\usepackage{amssymb}
\usepackage[mathscr]{euscript}
\usepackage{setspace}
\usepackage{lipsum}
\usepackage{slashed}
\usepackage{cancel}
\usepackage{multirow}
\usepackage[utf8]{inputenc}
\usepackage{mathtools}
\usepackage{braket}
\usepackage{bbold}
\usepackage{amsmath}
\usepackage{soul}
\usepackage{makecell}
\usepackage{chngcntr} 

\usepackage{placeins}

\usepackage{fontawesome5}
\usepackage{orcidlink}

\usetikzlibrary{calc}
\usepackage{siunitx}
\DeclareSIUnit{\year}{yr}
\DeclareSIUnit{\parsec}{pc}
\DeclareSIUnit{\eV}{e\kern-.05em V}
\DeclareSIUnit{\Jansky}{Jy}
\DeclareSIUnit{\sr}{sr}

\newcommand{\nocontentsline}[3]{}
\newcommand{\tocless}[2]{\bgroup\let\addcontentsline=\nocontentsline#1{#2}\egroup}

\def\dbar{{\mathchar'26\mkern-12mu \dd}}

\newcommand{\bea}{\begin{eqnarray}\begin{aligned}}
\newcommand{\eea}{\end{aligned}\end{eqnarray}}

\newcommand{\vecsigma}{\boldsymbol{\sigma}}
\newcommand{\GF}{G_{\rm F}}
\renewcommand{\Re}{\operatorname{Re}}
\renewcommand{\Im}{\operatorname{Im}}

\newcommand{\Vat}[1]{V_{\rm bg}|_{#1}}           
\newcommand{\Veven}{\Vat{\rm even}}

\newcommand{\Vevenodd}{\Vat{\rm even,\, odd}}

\newcommand{\Vbgphi}{V_{{\rm bg},\phi}}      
  
\newcommand{\Vbgnu}{V_{{\rm bg},\nu}}   

\newcommand{\Vphi}[1]{\Vbgphi|_{#1}}

\newcommand{\Vbg}[1]{V_{{\rm bg}}|_{#1}}
\newcommand{\Vbgeven}[1]{V_{{\rm bg}}|_{\rm even}}
\newcommand{\Vbgodd}[1]{V_{{\rm bg}}|_{\rm odd}}

\newcommand{\Vnu}[1]{\Vbgnu|_{#1}}

\newcommand{\Cphi}{\mathcal C_\phi}
\newcommand{\Cnu}{\mathcal C_\nu}

\newcommand{\eV}{\text{eV}}

\newcommand{\Eq}[1]{Eq.~(\ref{eq:#1})}

\newcommand{\psiinc}{\psi_\text{inc}}
\newcommand{\psisc}{\psi_\text{sc}}

\newcommand{\km}{\text{km}}

\newcommand{\Fig}[1]{Fig.~\ref{fig:#1}}

\newcommand{\mM}{m_\text{M}}

\newcommand{\vecalpha}{\bm{\alpha}}

\newcommand{\vecr}{\mathbf{r}}

\newcommand{\veckhat}{\hat{\mathbf{k}}}
\newcommand{\vecx}{\mathbf{x}}

\newcommand{\vecy}{\mathbf{y}}

\newcommand{\veck}{\mathbf{k}}
\newcommand{\vecp}{\mathbf{p}}
\newcommand{\vecq}{\mathbf{q}}
\newcommand{\vecn}{\mathbf{n}}
\newcommand{\vecv}{\mathbf{v}}

\newcommand{\vecF}{\mathbf{F}}

\newcommand{\vecnabla}{\pmb{\nabla}}

\newcommand{\vecS}{\boldsymbol{S}}
\newcommand{\vecd}{{\boldsymbol{d}}}
\newcommand{\tensorT}{\boldsymbol{T}}

\newcommand{\bmtx}{\begin{pmatrix}}
\newcommand{\emtx}{\end{pmatrix}}

\newcommand{\calA}{\mathcal{A}}
\newcommand{\calB}{\mathcal{B}}
\newcommand{\calC}{\mathcal{C}}
\newcommand{\calD}{\mathcal{D}}

\newcommand{\calS}{\mathcal{S}}
\newcommand{\calV}{\mathcal{V}}

\newcommand{\Fbg}[1]{\vecF_{\rm bg}|_{#1}}                 
\newcommand{\Fbgphi}[1]{\vecF_{{\rm bg},\phi}|_{#1}}        
\newcommand{\Fsca}[1]{\vecF_{\rm sc}|_{#1}}               
\newcommand{\Fsciso}[1]{\vecF_{\rm sc}^{\rm iso}|_{#1}}

\newcommand{\Ophi}{\mathcal O_\phi}
\newcommand{\Onu}{\mathcal O_\nu}

\newcommand{\Ogen}{\mathcal O}
\newcommand{\OSM}{\mathcal{O}_{\rm SM}}

\newcommand{\ieps}{i\epsilon}

\newcommand{\BigPsiinc}{\mathbf{\Psi}_{\rm inc}}
\newcommand{\BigPsisca}{\mathbf{\Psi}_{\rm sc}}

\def\beq{\begin{equation}}
\def\eeq{\end{equation}}

\usepackage{amsmath}

\begin{document}

\title{Background-Induced Forces Are Non-Reciprocal}

\preprint{DESY-26-176}

\author{Xucheng Gan\orcidlink{0000-0003-2834-7498}}
\email{xucheng.gan@desy.de}
\affiliation{Deutsches Elektronen-Synchrotron DESY, Notkestr. 85, 22607 Hamburg, Germany}

\author{Hailin Xu\orcidlink{0000-0002-9528-2068}}
\email{hailin.xu@sjtu.edu.cn}
\affiliation{State Key Laboratory of Dark Matter Physics, Tsung-Dao Lee Institute \& School of Physics and Astronomy, Shanghai Jiao Tong University, Shanghai 200240, China}
\affiliation{Key Laboratory for Particle Astrophysics and Cosmology (MOE) \& Shanghai Key Laboratory for Particle Physics and Cosmology, Shanghai Jiao Tong University, Shanghai 200240, China}

\graphicspath{{figs/}}

\begin{abstract}
We resolve a long-standing tension between two theoretical descriptions of background-induced forces: scattering theory predicts non-reciprocal forces that appear to violate Newton's third law, whereas finite-density field theory yields reciprocal pair potentials consistent with Newton's third law. We prove that background-induced forces are non-reciprocal. The two bodies form an open system, and the force emerges from the causal response of the background, so Newton's third law need not hold within the pair. The imbalance between the forces the two bodies exert on each other equals the rate of momentum transfer from the background to the pair through coherent scattering, after subtracting the scattering force on each body in isolation. In the real-time formalism, for both quadratically coupled scalar and neutrino backgrounds, the time-ordered pair potential is the source--target symmetrization of this response: it retains the equal-and-opposite part of the two forces but discards the component responsible for a nonzero net force on the pair. For scalars, the exact two-sphere solution and real-time lattice simulations establish non-reciprocity in the non-perturbative regime.
\end{abstract}

\maketitle



\section{Introduction}\label{sec:intro}

Macroscopic bodies immersed in particle backgrounds can experience background-induced forces~\cite{Gan:2025nlu,Bouley:2026frx,Barbosa:2024pkl,Grossman:2025cov,Cheng:2025fak}, also known as wake forces~\cite{VanTilburg:2024xib}. For ultralight scalar dark matter (ULDM), scattering arises from a quadratic coupling that induces a mass $\mM$ inside the body~\cite{VanTilburg:2024xib,Barbosa:2024pkl,delCastillo:2025rbr,Banerjee:2025dlo,Grossman:2025cov,Cheng:2025fak,Gan:2025nlu,Bouley:2026frx,Burrage:2025grx,Burrage:2026loe,Brzeminski:2026pgz}. A linear coupling to the matter density can be forbidden by CP for the light QCD axion~\cite{Hook:2018jle,DiLuzio:2021pxd,Kim:2022ype,Beadle:2023flm,Kim:2023pvt} or by an internal parity for a scalar~\cite{Piazza:2010ye,Banerjee:2022sqg,Gan:2023wnp,Kamionkowski:2024axz,deLima:2026xmt}. Quadratically coupled ULDM can be probed by precision measurements~\cite{Arvanitaki:2014faa,Stadnik:2016zkf,Kim:2022ype,Banerjee:2022sqg,Hees:2018fpg,Brzeminski:2026rox,Bouley:2026frx,Brzeminski:2026pgz,Gan:2026vph}, astrophysical observations~\cite{Hook:2017psm,Balkin:2022qer,Gomez-Banon:2024oux,Kumamoto:2024wjd,Bartnick:2025lbg,Gan:2025icr,Witte:2025ilt,Foster:2026mvs,Cheng:2026dsq}, and cosmology~\cite{Blum:2014vsa,Stadnik:2015kia,Sibiryakov:2020eir,Bouley:2022eer,Baryakhtar:2024rky,Baryakhtar:2025uxs,Ghosh:2025pbn}. Four-fermion interactions similarly generate forces in neutrino backgrounds~\cite{Horowitz:1993kw,Ferrer:1998ju,Ghosh:2022nzo,Blas:2022ovz,Ghosh:2024qai}, and other dark relics can also mediate such forces~\cite{Barbosa:2024pkl}. Background-induced forces can greatly exceed their vacuum counterparts~\cite{Moody:1984ba,Feinberg:1989ps,Ferrer:2000hm,Damour:2002mi,Olive:2007aj,Damour:2010rp,Damour:2010rm,Berge:2017ovy,Fichet:2017bng,Bauer:2023czj,Grossman:2025jub}, especially for highly occupied scalar modes~\cite{Ferrer:2000hm,VanTilburg:2024xib,Gan:2025nlu,Bouley:2026frx,Grossman:2025cov,Barbosa:2024pkl}. Accurate predictions are therefore important for interpreting equivalence-principle tests and fifth-force searches~\cite{Hees:2018fpg,Banerjee:2022sqg,Touboul:2022yrw,VanTilburg:2024xib,Gan:2025nlu,Fu:2026atp,Bouley:2026frx,Brzeminski:2026pgz,Chauhan:2024qew} and for designing searches for the neutrino force~\cite{Ghosh:2022nzo,Blas:2022ovz,Ghosh:2024qai}.

Two approaches are used to describe this interaction, but they disagree. Scattering theory gives a potential asymmetric under source--target reversal, $\vecr \rightarrow -\vecr$~\cite{VanTilburg:2024xib,Gan:2025nlu,Bouley:2026frx}. The finite-density potentials of Refs.~\cite{Horowitz:1993kw,Ferrer:1998ju,Ferrer:2000hm,Ghosh:2022nzo,Blas:2022ovz,Barbosa:2024pkl,Ghosh:2024qai,Grossman:2025cov,Cheng:2025fak}, obtained from time-ordered Feynman propagators, are exchange-symmetric and thus reciprocal. Ref.~\cite{Grossman:2025cov} attributes the difference to the choice of propagator and estimates that two potentials differ by an $\mathcal O(1)$ factor in the anisotropic backgrounds. The issue is not merely one of convention: the two prescriptions predict different forces on a test mass in the scalar wind and different signals in neutrino-background searches, and only one can describe the physical force on the body. The disagreement is qualitative: over a range of separations, the two prescriptions predict opposite directions for the force on one of the bodies.

We prove that these forces are non-reciprocal. Two bodies in a directional background form an open system: the background carries momentum, so the bodies need not conserve momentum among themselves. Consider a background with number flux $\Phi$ and momentum $\veck$, such as a scalar wave or neutrino beam. A scatterer with differential cross section $\dd\sigma/\dd\Omega'$ experiences a scattering force $\vecF_{\rm sc}=\Phi\int\dd\Omega' \, (\veck-\veck') \, \dd\sigma/\dd\Omega'$~\cite{Day:2023mkb,Gan:2025nlu}, where $\veck'$ is the outgoing momentum and $\Omega'$ denotes the scattering solid angle. An isolated spherical body $\calA$ experiences a scattering force $\Fsciso{\calA}=\Phi\int\dd\Omega' \, (\veck-\veck') \, \dd\sigma_\calA^{\rm iso}/\dd\Omega'$, where $\dd\sigma_\calA^{\rm iso}/\dd\Omega'$ is its differential scattering cross section. Let $\Fsca{12}$ be the scattering force on the pair treated as one scatterer, and $\vecF_\calA$ the total force on body $\calA$ in the pair. The background-induced force $\Fbg{\calA \Leftarrow \calB}\equiv\vecF_\calA - \Fsciso{\calA}$ is the change induced by $\calB$, including multiple-scattering effects and their interference to all orders. In a stationary state, momentum conservation for the field and the bodies together gives
$\vecF_1+\vecF_2=\Fsca{12}$, and hence
\bea
\label{eq:main_momentum_equation}
\Fbg{1 \Leftarrow 2}+\Fbg{2 \Leftarrow 1}
& = \Fsca{\rm int}\\
& = \Fsca{12}-\Fsciso{1}-\Fsciso{2}:
\eea
the background-induced forces add up to the momentum that the background delivers to the pair per unit time beyond what it delivers to each body alone. Coherent scattering gives $\Fsca{12}\neq\Fsciso{1}+\Fsciso{2}$, so generally the right-hand side does not vanish. Defining $\dd\sigma_{\rm int}\equiv\dd\sigma_{12}-\dd\sigma_1^{\rm iso}-\dd\sigma_2^{\rm iso}$, we have $\Fbg{1\Leftarrow2}+\Fbg{2\Leftarrow1}=\Phi\int\dd\Omega'\,(\veck-\veck')\,\dd\sigma_{\rm int}/\dd\Omega'$---a momentum-transfer rate that cannot arise from a single pair potential. In the Born regime, $\dd\sigma_{\rm int}$ reduces to the interference term between the two single-body amplitudes. We establish this in four independent ways. (i)~In the Born regime, the net background-induced force on the pair equals the momentum-transfer rate from two-center interference. (ii)~In the real-time formalism, the force is determined by the retarded response of the background, while the potential built from the Feynman propagator, is its exchange-even part. (iii)~An exact two-sphere multiple-scattering method and (iv)~lattice simulations confirm the non-reciprocal forces into the non-perturbative regime. Finally, averaging over the ULDM velocity distribution could even sharpen the asymmetry. Derivations and numerical details are in the Supplemental Material.
%
\begin{figure*}[t!]
\label{fig:mono_twosphere}
\centering
\includegraphics[width=\textwidth]{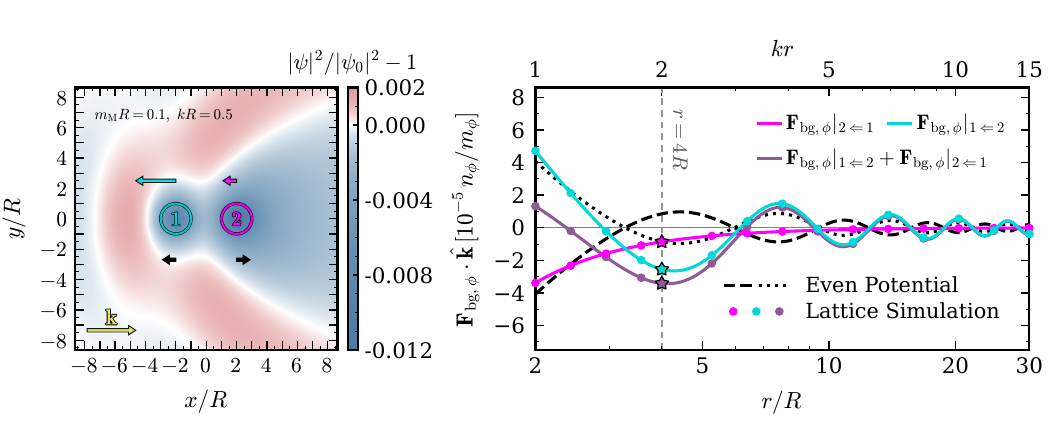}
\caption{Two identical spheres along the propagation axis $\hat{\veck}$ of a monochromatic scalar wave (sphere 1 upstream, cyan; sphere 2 downstream, magenta), with $\mM R=0.1$ and $kR=0.5$. {\bf Left.} $r=4R$~($kr=2$). The scalar distribution in the plane through the sphere centers, obtained from lattice simulations. The colored arrows indicate the non-reciprocal background-induced forces measured on the lattice, consistent with the Born result in \Eq{V_12_21_phi_concrete}, while the black arrows show the forces predicted by the even potential of Ref.~\cite{Grossman:2025cov}. {\bf Right.} $\vecF_{{\rm bg},\phi}\cdot \hat{\veck}$ versus separation $r$: T-matrix or Born results~(colored solid lines), lattice simulations (symbols), and predictions from the even potential~(black lines, dashed for sphere 2, dotted for sphere 1).}
\end{figure*}

\section{Scattering and Momentum Balance}\label{sec:scattering}

We consider a scalar $\phi$ coupled quadratically to the Standard Model~(SM), $\mathcal L\supset - (\phi^2/2\Lambda^2)\,\OSM$. Inside a body the operator $\OSM$ acquires an expectation value proportional to the matter density, and the interaction becomes $-\mM^2\,\phi^2/2$ with
\bea
\mM^2 \equiv \langle \OSM\rangle/\Lambda^2\,,
\eea
the matter-induced mass squared~\cite{Hees:2018fpg,Banerjee:2022sqg,Gan:2025nlu,Bouley:2026frx}. Read as a term in the field equation, it scatters the wave; read as the energy of the body in the field, it is the potential $\Vbgphi=m^2_{{\rm M}} \,\mathcal{V} \, \delta \langle\Ophi\rangle$ of Refs.~\cite{Gan:2025nlu,Bouley:2026frx}, where $\Ophi\equiv \phi^2/2$ and $\calV$ is the body volume. Writing $\phi=\Re[e^{-i E_\phi t}\,\psi(\vecx)]$ with $E_\phi = (m_\phi^2 + k^2)^{1/2}$, we obtain the Schr\"odinger equation for $\psi$ in the non-relativistic regime.

Consider a plane wave $\psiinc(\vecx)=|\psi_0| \, e^{i\veck\cdot\vecx}$ with local density $\rho_\phi=m_\phi^2|\psi_0|^2/2$, incident on two bodies separated by $\vecr=\vecx_2-\vecx_1$. In the Born regime, each body scatters the incident wave into an outgoing spherical wave $\psisc\propto e^{ikr}/r$. The scattered wave from body 1 interferes with the incident wave at body 2, with a relative phase $kr-\veck\cdot\vecr$. Reversing the roles of the two bodies gives $kr+\veck\cdot\vecr$. This yields the background-induced potential for body 2 induced by body 1~\cite{VanTilburg:2024xib,Gan:2025nlu,Bouley:2026frx},
\bea
\label{eq:V_12_21_phi_concrete}
& \Vphi{2\Leftarrow1}=-\frac{\Cphi}{r} \, \calD_\phi|_{2 \Leftarrow 1}\,,\quad \Cphi=\frac{\rho_\phi}{ m_\phi^2} \frac{g_{1} \, g_{2}}{4\pi}\,,\\
& \calD_\phi|_{2 \Leftarrow 1} = \cos\!\big(kr-\veck\cdot\vecr\big)\,,
\eea
where $g_{\calA} = m^2_{{\rm M},\calA} \calV_\calA$ is the scalar charge of the uniform body $\calA$ with volume $\calV_\calA$. The corresponding force is $\Fbgphi{2\Leftarrow1}=-\vecnabla_{\vecx_2}\Vphi{2\Leftarrow1}$. The potential $\Vphi{1\Leftarrow 2}$ follows from \Eq{V_12_21_phi_concrete} by
\bea
\label{eq:V_12_21_phi}
\Vphi{1\Leftarrow 2}(\vecr) = \Vphi{2 \Leftarrow 1}(-\vecr)\,,
\eea
and the corresponding force is $\Fbgphi{1\Leftarrow 2}=-\vecnabla_{\vecx_1}\Vphi{1\Leftarrow 2}$. For $2 \Leftarrow 1$, the phase difference between the scattered and incident waves is $kr-\veck\cdot\vecr$, vanishing in the forward direction and becoming $2kr$ in the backward direction.

For a relativistic neutrino beam with negative helicity $h=-1$, energy $E_\nu\gg m_\nu$, propagation direction $\veckhat$, and number flux $\Phi_\nu$, the Dirac equation (Supp., Sec.~\ref{sm:neutrino}) gives
\bea
\label{eq:directednu}
& \Vnu{2 \Leftarrow 1}=-\frac{\Cnu}{r}\,\calD_\nu\big|_{2 \Leftarrow 1}\,,\\
& \Cnu = \frac{ \Phi_\nu E_\nu \, \GF^2 \, g_{{\rm W}, 1} \, g_{{\rm W}, 2}}{\pi}\,,\\ 
& \calD_{\nu} \big|_{2 \Leftarrow 1}=(1+\hat{\veck} \cdot \hat{\vecr})\cos(kr-\veck\cdot\vecr)\\
& \quad \quad\quad\quad\quad - \frac{\hat{\veck} \cdot \hat{\vecr}}{E_\nu r}\sin(kr-\veck\cdot\vecr)\,.
\eea
We drop the helicity superscript for simplicity. $g_{{\rm W}, \calA}$ is the macroscopic weak vector charge of $\calA$, and $k\simeq E_\nu$. $kr-\veck\cdot\vecr$ describes the interference between the incident and scattered waves, while $1+\hat{\veck} \cdot \hat{\vecr}$ is the helicity factor, which vanishes for backscattering. The potential induced by body 2 and felt by body 1 is $\Vnu{1 \Leftarrow 2}\,(\vecr) = \Vnu{2 \Leftarrow 1}\,(-\vecr)$, similar to \Eq{V_12_21_phi}. The normalization and the charges are those of Ref.~\cite{Ghosh:2022nzo} (Supp, Sec.~\ref{sm:neutrino}).

The two directed potentials are related by exchanging the source and target, $\Vbg{1\Leftarrow2}(\vecr)=\Vbg{2\Leftarrow1}(-\vecr)$. We decompose the directed potential into its exchange-even and exchange-odd parts,
\bea
\label{eq:V_even_odd}
\Vevenodd=\frac{1}{2} \left[\Vbg{2\Leftarrow1}(\vecr)\pm\Vbg{1\Leftarrow2}(\vecr)\right]\,.
\eea
The sum of the two directed potentials is $2\,\Vbgeven{}$, while the sum of the mutual forces is
\bea
\Fbg{2\Leftarrow1}+\Fbg{1\Leftarrow2}
= -2\,\vecnabla_\vecr \Vbgodd{}\,,
\eea
which is generally nonzero and arises entirely from the exchange-odd part of the directed potential. Independently, in the Born regime the two-center interference term of the scattering cross section gives
\bea
\Phi \int\dd\Omega'\,(\veck-\veck')\,\frac{\dd\sigma_{\rm int}}{\dd\Omega'} = -2\,\vecnabla_\vecr \Vbgodd{}\,.
\eea
Thus, the non-reciprocal force imbalance is the rate of momentum transfer from the background to the pair through two-center scattering interference
\bea
\frac{\dd \sigma_{\rm int}}{\dd \Omega'} = |f_1 + f_2|^2 - |f_1|^2 - |f_2|^2 = 2\Re(f_1f_2^*)\,,
\eea
where $f_\calA$ is the scattering amplitude of $\calA$. For scalars in the Born regime, the two-center interference cross section is
\bea
\label{eq:sca_int_phi}
\frac{\dd\sigma_{{\rm int},\phi}}{\dd\Omega'}=\frac{g_{1} \, g_{2}}{8\pi^2}\cos[(\veck-\veck')\cdot\vecr]\,.
\eea
Doing the angular integral gives
\bea
\label{eq:scalarsum}
&\Fbgphi{1\Leftarrow2}+\Fbgphi{2\Leftarrow1}\\
& \quad  = \Cphi\,\vecnabla_\vecr\!\bigg[\frac{\cos(kr-\veck\cdot\vecr)-\cos(kr+\veck\cdot\vecr)}{r}\bigg]\,,
\eea
where the expression in brackets is proportional to $V_{{\rm bg},\phi}|_{\rm odd}$. At short distance $kr \ll 1$ the imbalance tends to $2 \, \Cphi \, k^2 \, \veckhat$, twice the scattering force of one body for equal charges: two unresolved bodies scatter as a single body. Ref.~\cite{Grossman:2025cov} motivates the exchange symmetry of its potential by the absence of net momentum transfer between the pair and the background; the interference term is exactly that transfer. For neutrinos with $h=-1$, the same identity holds, with the helicity factor $1+\hat{\veck} \cdot \hat{\veck}'$ in the differential cross section modifying the angular integral (see Supp., Sec.~\ref{sm:neutrino} for details).

The directional wind places the two bodies shown in \Fig{mono_twosphere} in unequal status. The downstream body $2$ sits in the shadow of its partner $1$: on the axis, $\Vphi{2\Leftarrow1}=-\Cphi/r$, independent of $k$, and body 2 is attracted toward the source. In contrast, the upstream body $1$ is immersed in the superposition of the incident and backscattered waves by body $2$, $\Vphi{1\Leftarrow2}=-(\Cphi/r)\cos2kr$, so its force oscillates in sign with the separation. For neutrinos with $h=-1$, the asymmetry is even sharper: helicity conservation forbids the leading far-field backscattering of massless left-handed neutrinos, leaving only a subleading $1/r^2$ contribution to the upstream wake, $\Vnu{1\Leftarrow2}=-(\Cnu/r)\sin(2E_\nu r)/(E_\nu r)$. The downstream body instead experiences $\Vnu{2\Leftarrow1}=-2\,\Cnu/r$. The potential of Refs.~\cite{Ghosh:2022nzo,Blas:2022ovz,Ghosh:2024qai}, $-(\Cnu/r)[1+\sin(2E_\nu r)/(2E_\nu r)]$ on the axis, is their average: its leading $1/r$ term is half of the physical downstream wake, while no such term exists upstream.

\section{Which Green's function: in--out versus in--in}\label{sec:inin}

\begin{figure}[t]
\label{fig:contour}
\centering
\includegraphics[width=0.95\columnwidth]{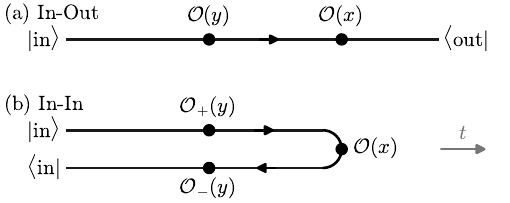}
\caption{(a)~In--out contour: A single branch with time-ordered operators. (b)~In--in contour: Forward ($+$) and backward ($-$) branches. Opposite-sign source insertions at $y$ combine to yield the retarded response at $x$.}
\end{figure}

The discrepancy between Refs.~\cite{VanTilburg:2024xib,Gan:2025nlu,Bouley:2026frx} and Refs.~\cite{Ghosh:2022nzo,Grossman:2025cov} originates in the choice of contour component.
Let
\bea
\Pi_{ab}(x,y)=
\langle T_{\rm C}\,\Ogen_a(x) \, \Ogen_b(y)\rangle_c
\eea
denote the connected correlator of the operator coupled to matter,
with $a,b=\pm$ labeling the forward and backward branches
as given in Fig.~\ref{fig:contour}(b)~\cite{Schwinger:1960qe,Keldysh:1964ud,
Chou:1984es,Landsman:1986uw}. Here $T_{\rm C}$ denotes ordering along the closed time contour, while the subscript $c$ denotes the connected part of the correlator. $\Ophi=\phi^2/2$ for scalars and
$\Onu=\nu^\dagger_L \nu_L$ for neutrinos.
Only background-dependent contributions are retained.
The loop calculations of
Refs.~\cite{Horowitz:1993kw,Ferrer:1998ju,Ferrer:2000hm,Ghosh:2022nzo,Blas:2022ovz,Barbosa:2024pkl,Grossman:2025cov,Cheng:2025fak},
with one Feynman propagator and one finite-density insertion,
use the time-ordered component and extract a pair potential
following the vacuum prescription as shown in \Fig{contour}(a).

The background-induced force on the body $\calA$ is the in--in expectation value $\Fbgphi{\calA \Leftarrow \calB}=-\vecnabla_{\vecx_\calA} \delta_\calB \langle H_\calA\rangle$, where $H_\calA$ is the interaction Hamiltonian between $\calA$ and the background field, and $\delta_\calB$ denotes the Born-order change induced by $\calB$. With the observable at $x$ on the $+$ branch, the source at $y$
contributes on both branches with opposite signs. Thus,
\begin{equation}
\label{eq:ctp_response}
\Pi_F=-i\,\Pi_{++}\,,
\quad
\Pi_R=-i\,(\Pi_{++}-\Pi_{+-})\,.
\end{equation}
The retarded susceptibility $\Pi_R$ equals
$-i\Theta(t_x-t_y)\langle[\Ogen(x),\Ogen(y)]\rangle$
and vanishes when the source lies in the future.
Using $\Pi_F$ in place of $\Pi_R$ therefore omits the
backward-branch contribution required for the mechanical force.
In many-body linear-response theory~\cite{Abrikosov:1965,coleman2015introduction,altland2010condensed},
the Kubo formula~\cite{Kubo:1957mj} gives
\begin{equation}
\delta_1 \langle\Ophi(x)\rangle
=
\int\dd^4y\,\Pi_{R,\phi}(x,y)\,m^2_{{\rm M},1}(\vecy)\,.
\label{eq:kubo}
\end{equation}
The background-dependent susceptibility is a closed-time-path
bubble built from a retarded field propagator and a background
correlation function~\cite{Badurina:2026owr,Badurina:2026myo}.
It describes causal scattering from body 1 to body 2 and,
for static bodies, reproduces the directed
potential~\eqref{eq:V_12_21_phi_concrete}~(Supp., Sec.~\ref{sm:real_time_formalism}).

For a stationary and homogeneous background, we define the
zero-frequency kernels
$\Pi_{R,F}(\omega=0,\vecr) \equiv\int\dd\tau\,\Pi_{R,F}(\tau,\vecr)$ with $\tau = t_x - t_y$.
They satisfy
\begin{equation}
\Re\,\Pi_F(\omega=0,\vecr)
=
\frac12\left[
\Pi_R(\omega=0,\vecr)+\Pi_R(\omega=0,-\vecr)
\right]\,.
\label{eq:lemma}
\end{equation}
For point-like scalar charges,
\bea
\label{eq:V_scalar_retarded}
\Vphi{2\Leftarrow1}=g_{1} \, g_{2} \, \Pi_{R,\phi}(\omega=0,\vecr)\,.
\eea
The time-ordered potential therefore retains only the
exchange-even response.
The omitted exchange-odd response is associated with
on-shell scattering of background quanta
(Supp., Sec.~\ref{sm:real_time_formalism}).
Mode by mode, the retarded field propagator carries the
components $e^{\mp i E_\phi t}$ of the real scalar background
into outgoing waves $e^{\pm ikr}$, whereas the Feynman
propagator makes the negative-frequency component incoming.
This replaces the directed potential $\cos(kr-\veck\cdot\vecr)/r$ by its source--target average $(1/2) \times [\cos(kr-\veck\cdot\vecr)+\cos(kr+\veck\cdot\vecr)]/r$.
The potential of Ref.~\cite{Grossman:2025cov} is consequently $\Vphi{\rm even}$, missing $\Vphi{\rm odd}$, whose negative gradient contributes equally to both bodies and generates the nonzero force sum in \Eq{scalarsum}.
The same branch distinction applies to neutrinos:
the pair potential of Refs.~\cite{Ghosh:2022nzo,Blas:2022ovz,Ghosh:2024qai}
is the exchange average of the two directed neutrino potentials~(Supp., Secs.~\ref{sm:neutrino} and \ref{sm:real_time_formalism}).

\section{Non-Perturbative Methods}\label{sec:non_pert}

To investigate the non-perturbative regime beyond the Born approximation~\cite{Hees:2018fpg,Gan:2025nlu,Bouley:2026frx}, we employ two independent methods: (i) a transition-matrix~(T-matrix) multiple-scattering method previously used in electromagnetism and acoustics~\cite{waterman1965matrix,liang1967scattering,peterson1973t,gaunaurd1995acoustic,gumerov2002computation}, which extends the single-sphere partial-wave treatment of Refs.~\cite{Gan:2025nlu,Bouley:2026frx} to two spheres. (ii) a lattice simulation of the time-dependent Schr\"odinger equation.

For an isolated sphere $\calA$, let $\BigPsiinc|_\calA$ denote the regular partial-wave coefficients of the incident plane wave $\psiinc$ and $\BigPsisca|_\calA$ the outgoing partial-wave coefficients of the scattered field $\psisc$. The exact transition matrix relates them by $\BigPsisca|_\calA = \mathbb{T}_\calA \, \BigPsiinc|_\calA$. For two spheres, we have
\bea
\label{eq:T_matrix_twosphere}
\BigPsisca|_1 &=
\mathbb{T}_1(\BigPsiinc|_1+\mathbb{S}_{12} \, \BigPsisca|_2)\,,\\
\BigPsisca|_2 &=
\mathbb{T}_2(\BigPsiinc|_2+\mathbb{S}_{21} \, \BigPsisca|_1)\,.
\eea
The translation matrix $\mathbb{S}_{\calA\calB}$ re-expands the outgoing wave from sphere $\calB$ into regular partial waves centered on sphere $\calA$. Solving \Eq{T_matrix_twosphere} gives $\BigPsisca|_1  = \mathbb{T}_1 \, \BigPsiinc|_1 + \mathbb{T}_1 \mathbb{S}_{12} \mathbb{T}_2 \, \BigPsiinc|_2 + \cdots$ and $\BigPsisca|_2 = \mathbb{T}_2 \, \BigPsiinc|_2 + \mathbb{T}_2 \mathbb{S}_{21} \mathbb{T}_1 \, \BigPsiinc|_1 + \cdots$, resummed to all orders by the full solution~(see Supp., Sec.~\ref{sm:tmatrix_lattice}). As an independent first-principles verification, we solve the 3D time-dependent Schr\"odinger equation~(see Supp., Sec.~\ref{sm:tmatrix_lattice}). In the stationary stage, we compute the force on each sphere from the stress-energy tensor flux through a closed surface enclosing it:
\bea
\vecF_\calA = -\oint_{\calS_\calA} \, \dd \vecS \cdot \langle \tensorT \rangle\,,
\eea
where $\calS_\calA$ is a closed surface in vacuum enclosing body $\calA$ alone. The background-induced force follows by subtracting the isolated-sphere scattering force.

For the identical spheres of radius $R$ in \Fig{mono_twosphere}, the Born, T-matrix, and lattice forces agree across the weak-coupling separation scan. At $r=4R$ the left panel shows the lattice field profile. The two forces do not cancel. The downstream force remains attractive in the shadow of sphere 1, while interference between the incident and backscattered waves upstream makes the upstream force oscillate in sign with $kr$. In contrast, the even potential~\cite{Grossman:2025cov} predicts equal and opposite forces with the wrong sign downstream and too small a magnitude upstream at this separation.

The T-matrix method and lattice simulations can extend our analysis beyond the Born regime, $\mM > \max(R^{-1},k)$, where the screening effect becomes important~\cite{Gan:2025nlu,Bouley:2026frx}. We verify that \Eq{main_momentum_equation} continues to hold. Beyond Born, the background-induced forces $\Fbgphi{2\Leftarrow1}$ and $\Fbgphi{1\Leftarrow2}$ include not only the gradient forces from the resummed wakes but also changes in each sphere's own scattering force caused by the presence of the other sphere. The upstream sphere $1$ shadows the downstream sphere $2$, reducing the incident flux, while the upstream force $\Fbgphi{1\Leftarrow2}$ arises from interference between the incident and backscattered waves. These distinct effects preserve non-reciprocity throughout the entire coupling range, from the perturbative to the non-perturbative regime~(Supp., Sec.~\ref{sm:tmatrix_lattice}).

\begin{figure}[t]
\label{fig:ensemble}
\centering
\includegraphics[width=0.95\columnwidth]{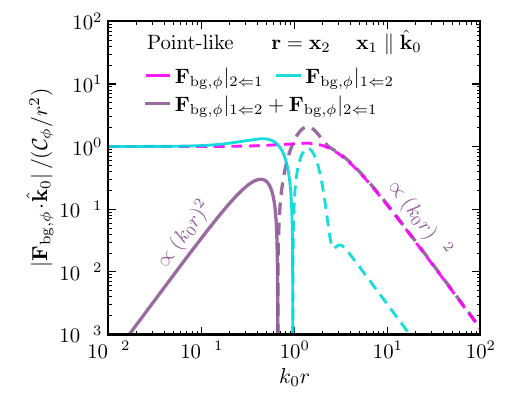}
\caption{BMB-averaged Born force form factors versus $k_0r$ for point-like bodies ($r/R\gg1$, $k_0 R\ll 1$). Sphere 1 is upstream and sphere 2 downstream. Solid and dashed lines indicate forces parallel and antiparallel to $\veck_0$, respectively.}
\end{figure}

\section{Ensemble average}\label{sec:ensemble}

In the Milky Way, the virialized DM halo is described by a Maxwell--Boltzmann distribution. The Solar System's motion through the halo gives rise to a boosted Maxwell--Boltzmann (BMB) distribution in the laboratory frame, characterized by a mean momentum $\veck_0 = m_\phi \vecv_0$ and momentum dispersion $\sigma_k=k_0/\sqrt{2}$, where $v_0 \simeq 250\,\km/s$~\cite{Baxter:2021pqo}. The potential form factor in the Born regime is thus~\cite{VanTilburg:2024xib,Gan:2025nlu,Bouley:2026frx}
\bea
\label{eq:potential_form_factor}
\mathcal{F}_\phi|_{2 \Leftarrow 1} = \langle \calD_{\phi}|_{2 \Leftarrow 1} \rangle_\veck = \int \dbar^3 \veck \frac{f_\phi(\veck)}{n_\phi}  \cos(kr - \veck \cdot \vecr)\,,
\eea
where $\dbar^3 \veck \equiv \dd^3 \veck/(2\pi)^3$, $\langle \cdots \rangle_\veck$ denotes the momentum average, and $f_\phi(\veck) = n_\phi \, (2\pi/\sigma_k^2)^{3/2}\,e^{-(\veck-\veck_0)^2/(2\,\sigma_k^2)}$ is the BMB distribution. Analytical results in the forward and backward directions are given in Ref.~\cite{Gan:2025nlu}, and the symmetrized form factor in Ref.~\cite{Grossman:2025cov}. We provide the closed-form result for arbitrary directions in Supp.~Sec.~\ref{sm:ensemble}.

\Fig{ensemble} shows the corresponding force form factors $|\vecF_{{\rm bg},\phi}\cdot\hat{\veck}_0|/(\Cphi/r^2)$ in the Born regime. At small $k_0r$, $\Fbgphi{1\Leftarrow2}+\Fbgphi{2\Leftarrow1}$ is small compared with either force, so Newton's third law holds approximately within the pair. For $k_0r\gtrsim1$, $|\Fbgphi{2 \Leftarrow 1}|\gg|\Fbgphi{1 \Leftarrow 2}|$. The monochromatic forward potential scales as $1/r$, while ensemble averaging in \Eq{potential_form_factor} suppresses the oscillatory backward potential $\propto\cos(2kr)/r$ by destructive interference. After averaging, both forces can still point against the wind $\veck_0$, as in \Fig{mono_twosphere}. Directional neutrino backgrounds show a similar asymmetry (Supp., Sec.~\ref{sm:ensemble}).

\section{Discussion}\label{sec:discussion}

Background-induced forces emerge from the causal response of an open system, and they are non-reciprocal: the directional wind places the upstream and downstream bodies in inequivalent environments, while the momentum gained by the pair is supplied by the background through two-center scattering interference. Four independent routes---Born scattering, the real-time response functions, multiple scattering and lattice simulations---agree with each other and with Refs.~\cite{VanTilburg:2024xib,Gan:2025nlu,Bouley:2026frx}. The potentials of Refs.~\cite{Ghosh:2022nzo,Grossman:2025cov} capture the exchange-even response $\Veven$, including the even parts of the directed incoherence form factors. The omitted exchange-odd part accounts for their net momentum gain from the background. Similar non-reciprocal effects arise in optical binding~\cite{dholakia2010colloquium,sukhov2015actio,chen2015lateral,Rieser:2022nye,Rudolph:2024cey}, ion wakes in plasmas~\cite{ivlev2011complex,ivlev2015statistical}, and magnetic systems~\cite{yu2020magnon,Zou:2023uha,Hanai:2024mio}. Here we resolve this theoretical discrepancy in particle physics and show how non-reciprocity affects search templates for scalar dark matter and neutrino backgrounds. Because this mechanism arises from the spacetime structure of causal response and from momentum balance in open systems, rather than specific internal structure or microscopic interactions, we expect it to extend to other backgrounds.

\begin{acknowledgments}
We are especially grateful to Kevin Zhou for insightful discussions, thoughtful suggestions on the manuscript, and generously sharing his earlier notes with us. We thank Christopher Dessert, Rouven Essig, Joonas Hirvonen, Nicholas Rodd, G\'eraldine Servant, Huangyu Xiao, and Zilu Zhou for helpful discussions. X.G. also thanks Zhifang Lin and Yikun Jiang for insightful discussions on the optical binding analogy. The work of X.G. is supported by the Deutsche Forschungsgemeinschaft under Germany’s Excellence Strategy - EXC2121 ``Quantum Universe'' - 390833306. H.X. is supported by the Siyuan Postdoctoral (Overseas Talent Recruitment) Program of Shanghai Jiao Tong University and the Shanghai ``Super Postdoc'' Incentive Program.
\end{acknowledgments}

\bibliography{References}

\clearpage
\onecolumngrid
\setcounter{section}{0}
\setcounter{equation}{0}
\setcounter{figure}{0}
\setcounter{table}{0}
\setcounter{secnumdepth}{2}
\renewcommand{\thesection}{S\arabic{section}}
\renewcommand{\theequation}{S\arabic{equation}}
\renewcommand{\thefigure}{S\arabic{figure}}
\renewcommand{\thetable}{S\arabic{table}}

\renewcommand{\theHsection}{supp.\arabic{section}}
\renewcommand{\theHequation}{supp.\arabic{equation}}
\renewcommand{\theHfigure}{supp.\arabic{figure}}
\renewcommand{\theHtable}{supp.\arabic{table}}

\begin{center}
{\large\bfseries Supplemental Material for ``Background-Induced Forces Are Non-Reciprocal''}\\[15pt]
Xucheng Gan and Hailin Xu
\end{center}
\vspace{0pt}
\noindent

This Supplemental Material presents the derivations and numerical details supporting the Letter. We derive the scalar and neutrino background-induced forces and their momentum-balance relations, establish their connection to the real-time formalism, and present the multiple-scattering, lattice-simulation, and ensemble-averaging results. Equation numbers without the prefix S refer to the Letter.

\section*{Contents}
\startcontents[supp]
\begingroup
  \hypersetup{linktoc=all}
  \printcontents[supp]{supp}{1}{\setcounter{tocdepth}{1}}
\endgroup

\section{Quadratically Coupled Scalar}\label{sm:scalar}

We start with the Lagrangian $\mathcal{L} \supset -(\phi^2/2\Lambda^2) \, \mathcal{O}_{\rm SM}$, in which an additional symmetry, $\mathbb{Z}_2:\,\phi \rightarrow - \phi$, forbids the corresponding linear interaction. Such quadratic interactions arise in models of light QCD axions~\cite{Hook:2018jle,DiLuzio:2021pxd,Kim:2022ype,Beadle:2023flm,Kim:2023pvt} or scalars~\cite{Piazza:2010ye,Banerjee:2022sqg,Gan:2023wnp}. Inside the ordinary matter, the expectation value $\langle \mathcal{O}_{\rm SM} \rangle$ shifts the scalar mass. At first Born order, the incident wave $\psiinc(\vecx) = \abs{\psi_0} \, e^{i \veck \cdot \vecx}$ scattered by body $\calA$ follows from the Lippmann--Schwinger equation as
\bea
\label{eq:psi_born_1st_order}
\psi|_\calA(\vecx) \simeq \psiinc(\vecx) + \int_{\calV_\calA} \dd^3 \delta \vecx_\calA \,m_{{\rm M},\,\calA}^2(\delta \vecx_\calA) \, G^{(+)}(\vecx - \vecx_\calA - \delta \vecx_\calA) \, \psiinc(\vecx_\calA+\delta \vecx_\calA)\,.
\eea
$\vecx_\calA$ is a reference point on body $\calA$, and $\delta\vecx_\calA$ denotes the displacement of a volume element relative to this point. The first and second terms represent the incident and scattered waves, respectively. The outgoing free-space Green's function of the Helmholtz equation is
\bea
\label{eq:G_plus}
G^{(+)}(\vecx) =  - \frac{e^{i \abs{\veck}\abs{\vecx}}}{4\pi \abs{\vecx}}\,.
\eea
From the geodesic motion of test mass $\calB$ in the scalar-dependent effective metric~\cite{Gan:2025nlu,Bouley:2026frx}, the background-induced potential sourced by $\calA$ and experienced by $\calB$ in the Born regime is
\bea
\label{eq:Vbgphi_1_to_2}
\Vbgphi|_{\calB \Leftarrow \calA} \equiv \delta_\calA \langle H_{\calB} \rangle= \int_{\calV_\calB} \dd^3 \delta \vecx_\calB \, m_{{\rm M},\calB}^2(\delta \vecx_\calB) \, \delta_\calA \langle \mathcal{O}_\phi(\vecx_\calB + \delta \vecx_\calB) \rangle\,,
\eea
where $\delta_\calA$ represents the variation induced by the source mass $\calA$. Here, we have $\delta_\calA \langle \mathcal{O}_\phi \rangle = (1/4)\times 2\Re[\psiinc^*\,\psisc|_\calA]$, where $\psisc|_\calA$ is the wave scattered by source $\calA$, as given in \Eq{psi_born_1st_order}. The background-induced potential experienced by $2$ sourced by $1$ is thereby
\bea
\label{eq:Vbgphi_1_to_2_supp}
\Vbgphi|_{2 \Leftarrow 1} = \int_{\calV_1} \dd^3 \delta \vecx_1 \, m_{{\rm M},1}^2\,(\delta \vecx_1) \, \int_{\calV_2} \, \dd^3 \delta \vecx_2 \, m_{{\rm M},2}^2\,(\delta \vecx_2) \, \Pi_{R,\phi}(\omega = 0,\,\vecd)\,,
\eea
where $\vecd$ is the displacement vector from a volume element in body $1$ to one in body $2$,
\bea
\label{eq:vecd_def}
\vecd = \vecx_2+\delta \vecx_2-\vecx_1-\delta \vecx_1\,.
\eea
In \Eq{Vbgphi_1_to_2_supp}, $\Pi_{R,\phi}$ is actually the retarded susceptibility of $\mathcal{O}_\phi$ at zero frequency~(Supp., Sec.~\ref{sm:real_time_formalism}), and is given by
\bea
\label{eq:PiR_phi_supp}
\Pi_{R,\phi}(\omega = 0,\,\vecd) = - \frac{\abs{\psi_0}^2}{8 \pi} \frac{\cos(\abs{\veck}\abs{\vecd} - \veck \cdot \vecd )}{\abs{\vecd}}\,,
\eea
which is consistent with Refs.~\cite{VanTilburg:2024xib,Gan:2025nlu}. The asymmetry $\Pi_{R,\phi}(0,\vecd)\neq\Pi_{R,\phi}(0,-\vecd)$ reveals the non-reciprocal nature of the background-induced forces between bodies $1$ and $2$. The sum of the background-induced forces exerted by bodies $1$ and $2$ on each other is then given by
\bea
\label{eq:F1to2_plus_F2to1}
\Fbgphi{2\Leftarrow1}+\Fbgphi{1\Leftarrow2} = \frac{\abs{\psi_0}^2}{4\pi} \int_{\calV_1} \dd^3 \delta \vecx_1 \, m_{{\rm M},1}^2\,(\delta \vecx_1) \, \int_{\calV_2} \, \dd^3 \delta \vecx_2 \, m_{{\rm M},2}^2\,(\delta \vecx_2) \, \vecnabla_\vecd \left[\frac{ \sin(\abs{\veck} \abs{\vecd}) \, \sin(\veck \cdot \vecd) }{\abs{\vecd}}\right]\,.
\eea

We now compute the interference term of the scattering force of a quadratically coupled scalar. From \Eq{psi_born_1st_order}, in the far-field limit $\abs{\vecx} \rightarrow \infty$, we have the scattering amplitude of $\calA$
\bea
f_{\calA, \phi}\,(\veck',\veck) = - \frac{1}{4\pi} \int_{\calV_\calA} \dd^3 \delta \vecx_\calA \, m^2_{{\rm M},\,\calA}(\delta \vecx_\calA) \, e^{ - i \, (\veck'-\veck) \cdot (\vecx_\calA + \delta \vecx_\calA)}.
\eea
The interference contribution to the momentum-transfer rate is
\bea
\label{eq:Flux_int_sca}
\Phi_\phi \int \dd \Omega' \, (\veck - \veck') \, \frac{\dd \sigma_{{\rm int},\phi}}{\dd \Omega'} = \frac{\Phi_\phi}{8 \pi^2} \int_{\calV_1} \dd^3 \delta \vecx_1 \, m_{{\rm M},1}^2\,(\delta \vecx_1) \, \int_{\calV_2} \, \dd^3 \delta \vecx_2 \, m_{{\rm M},2}^2\,(\delta \vecx_2) \, \int \dd \Omega' \, \, \vecnabla_{\vecd} \left[ \sin\left( (\veck - \veck') \cdot \vecd \right) \right]\,.
\eea
The interference contribution to the differential cross section is $\dd\sigma_{{\rm int},\phi}/\dd\Omega'=2\Re(f_{1,\,\phi} \, f_{2,\,\phi}^*)$, and the scalar number flux is $\Phi_\phi=n_\phi v = |\psi_0|^2 k/2$. Using the identity
$\int\dd\Omega' \, \sin[(\veck-\veck')\cdot\vecd]=4\pi\sin(\veck\cdot\vecd)\sin(kd)/(kd)$, we find that \Eq{F1to2_plus_F2to1} agrees with \Eq{Flux_int_sca}, thereby deriving \Eq{main_momentum_equation} in the main text for bodies of arbitrary shape within the Born regime. This shows that Newton's third law is generally violated within the two-body system whenever the interference contribution to the momentum transfer is nonzero.

The same momentum-balance identity holds beyond the Born approximation. In a stationary state, the momentum conservation law gives
\bea
\label{eq:F1_plus_F2_stress_tensor_flow}
\vecF_1 + \vecF_2 = -\oint_{\calS_{12}} \, \dd \vecS \cdot \langle \tensorT \rangle = - \Phi \int \dd \Omega' \, \veck' \, \abs{f_{12}(\veck',\veck)}^2 + \Phi \, \veck\, \frac{4\pi}{k} \Im f_{12}(\veck,\veck)\,,
\eea
where $\calS_{12}$ is a closed surface enclosing both bodies, and $f_{12}$ is the full two-body scattering amplitude. Here, the time-averaged stress tensor in a stationary stage is
\bea
\label{eq:scalar_stress_tensor}
\langle T_{ij} \rangle =
\frac{1}{2}\Re\!\left[(\partial_i\psi)^*\,\partial_j\psi\right]
+\frac{\delta_{ij}}{4}\left(k^2|\psi|^2-|\vecnabla\psi|^2\right),
\eea
which is obtained by time-averaging the spatial components of 
$T_{\mu\nu}=\partial_\mu\phi\,\partial_\nu\phi-\eta_{\mu\nu}\mathcal{L}$. The second equality in \Eq{F1_plus_F2_stress_tensor_flow} is obtained by substituting $\psi(\vecx)\simeq |\psi_0| (e^{i\veck\cdot\vecx}
+ f_{12} \, e^{ikx}/x)$ in the far-field limit $\abs{\vecx}\rightarrow\infty$. The first term on the right-hand side of \Eq{F1_plus_F2_stress_tensor_flow} represents momentum carried away by the scattered wave. The second, obtained by angular integration of the interference term with phase factor $e^{ikx(1-\hat{\veck}\cdot\hat{\vecx})}$, represents momentum removed from the incident wave. For this interference term, non-forward contributions either oscillate rapidly or vanish, so only $\veck'=\veck$ contributes to the angular integral, leaving no explicit angular integration. For elastic scattering, the optical theorem which is essentially energy conservation, gives
$\sigma_{12} = \int \dd \Omega' \, |f_{12}(\veck',\veck)|^2 = (4\pi/k)\Im f_{12}(\veck,\veck)$. Combining with the definition $\Fbg{\calA \Leftarrow \calB}\equiv\vecF_\calA - \Fsciso{\calA}$, we obtain
\begin{equation}
\label{eq:supp_momentum_equation}
\Fbg{2 \Leftarrow 1} + \Fbg{1 \Leftarrow 2}
=\Phi\int \dd \Omega'\,
(\mathbf k-\mathbf k') \left[ \frac{\dd\sigma_{12}}{\dd\Omega'} - \frac{\dd\sigma_{1}^{\rm iso}}{\dd\Omega'} - \frac{\dd\sigma_{2}^{\rm iso}}{\dd\Omega'} \right]\,,
\end{equation}
equivalent to \Eq{main_momentum_equation}. This establishes the momentum-balance identity at arbitrary coupling. In the Born regime, in the long-wavelength and large-separation limit, $kR_{1,2}\ll1$ and $r\gg R_{1,2}$, our results reduce to
Eqs.~\eqref{eq:V_12_21_phi_concrete}, \eqref{eq:sca_int_phi}, and~\eqref{eq:scalarsum} of the main text. Beyond these limits, finite-size and screening effects, as discussed in Ref.~\cite{Gan:2025nlu}, can further suppress the forces. We use the scalar case as an example, and the discussion extends directly to neutrino forces, introducing only algebraic complications from spinor structure.

\section{Neutrino Force from the Dirac Equation}\label{sm:neutrino}

Here we derive the neutrino background-induced force directly from the Dirac equation, providing, to our knowledge, the first such treatment. Compared with previous finite-density-field-theory approaches~\cite{Horowitz:1993kw,Ferrer:1998ju,Ghosh:2022nzo,Blas:2022ovz,Ghosh:2024qai}, this method makes the non-reciprocal nature of the force manifest. Here we restrict our discussion to Dirac neutrinos, but the approach can also be directly extended to the Majorana case. 

We start with the four-Fermi Lagrangian $\mathcal{L} \supset - (G_{\rm F}/\sqrt{2}) \, [\bar{\nu} \gamma_\mu (1-\gamma^5)\nu]\,[\bar{N} \, \gamma^\mu\, (g_V - g_A \gamma^5)N]$. For the unpolarized matter at rest, the axial current $\langle\overline{N} \gamma^\mu \gamma^5 N\rangle$ vanishes, thus we have $\langle \bar{N} \gamma^\mu (g_V - g_A \gamma^5)N \rangle = g_V n_N \delta^\mu_0$, where $n_N$ is the nucleon number density. Then we have the Dirac equation
\bea
\label{eq:Dirac_eq}
i \, \partial_t \, \nu = [ - i \, \vecalpha \cdot \vecnabla + \beta\,m_\nu + V_{\rm W} \,  P_L ] \, \nu \,.
\eea
The matter potential, also known as the Wolfenstein potential, is $V_{\rm W} = \sqrt{2}\,G_{\rm F}\,g_V\,n_N$. In the chiral representation used in \Eq{Dirac_eq},
\bea
\alpha^i = \gamma^0 \gamma^i = 
\begin{pmatrix}
- \sigma^i & 0\\
0 & \sigma^i
\end{pmatrix}\,, 
\quad \quad
\beta = \gamma^0 = 
\begin{pmatrix}
0 & I_2\\
I_2 & 0 
\end{pmatrix}\,,
\quad \quad 
P_L = \frac{1-\gamma^5}{2} = 
\begin{pmatrix}
I_2 & 0 \\
0 & 0 
\end{pmatrix}\,,
\eea
where $\alpha^i$ and $\beta$ are the Dirac matrices, $\gamma^\mu$ are gamma matrices, $\sigma^i$ are the Pauli matrices, and $P_L$ is the left-chiral projection operator. $I_2$ denotes the $2\times2$ identity matrix, and $\nu$ is the four-component spinor.

For an incident neutrino of energy $E_\nu = (m_\nu^2 + k^2)^{1/2}$ and helicity $h/2$, with $h=\pm1$, we take a positive-energy plane-wave solution of the free Dirac equation,
\bea
\nu^{h}_{{\rm inc}}(t,\vecx) = \sqrt{\frac{n_{\nu}^{h}}{2 E_\nu}} \, u_h(\veck) \, e^{-i E_\nu t + i \veck \cdot \vecx}\,, 
\quad \quad \quad
u_h(\veck)=
\begin{pmatrix}
\sqrt{E_\nu-hk}\,\chi_h\\
\sqrt{E_\nu+hk}\,\chi_h
\end{pmatrix}\,.
\eea
$n_{\nu}^{h}$ is the number density of incident neutrinos with helicity $h/2$. $\chi_h$ is a normalized two-component helicity eigenspinor satisfying $\hat{\veck}\cdot\vecsigma\,\chi_h=h\chi_h$, and $u_h$ is the corresponding positive-energy Dirac spinor with $u_h^\dagger u_h=2 E_\nu$. For the potential in the Born regime, the first order solution of the four-component Lippmann--Schwinger equation is
\begin{equation}
\label{eq:nu_born_extended}
\nu^{h}|_\calA(t,\vecx) \simeq \nu^{h}_{{\rm inc}}(t,\vecx)
+\int_{\calV_\calA}\dd^3\delta\vecx_\calA\,
G^{(+)}_{\nu}(\vecx-\vecx_\calA-\delta\vecx_\calA)\,
V_{{\rm W},\,\calA}(\delta\vecx_\calA)\,P_L\,
\nu^{h}_{\rm inc}(t,\vecx_\calA+\delta\vecx_\calA)\,,
\end{equation}
where $G^{(+)}_{\nu}$ is the outgoing $4 \times 4$ Green's function
of the free Dirac Hamiltonian, given by
\begin{equation}
\begin{aligned}
G^{(+)}_{\nu}(\vecx) =
(E_\nu-i\boldsymbol\alpha\cdot\vecnabla_{\vecx}+\beta \, m_\nu)\,G^{(+)}(\vecx)\,.
\end{aligned}
\label{eq:nu_dirac_green}
\end{equation}
Similar to the scalar result in \Eq{Vbgphi_1_to_2}, the background-induced potential for $\calB$ due to $\calA$ in a neutrino background of helicity $h/2$ is
\bea
\label{eq:Vbgnu_1_to_2}
V_{{\rm bg},\nu}^{h}\big|_{\calB\Leftarrow \calA} = \delta_\calA \langle H_{\calB} \rangle_h = \int_{\calV_\calB} \dd^3 \delta \vecx_\calB \, V_{{\rm W},\calB}(\delta \vecx_\calB)\, \delta_\calA \, \langle \mathcal{O}_\nu(\vecx_\calB + \delta \vecx_\calB) \rangle_h\,,
\eea
where $\delta_\calA \langle \mathcal{O}_\nu \rangle_h = 2\Re\!\left[
(\nu_{\rm inc}^{h})^\dagger P_L \, \nu^{h}_{\rm sc}|_\calA \right]$ and $\nu^{h}_{\rm sc}|_\calA$ denotes the scattered wave function sourced by $\calA$, as given in \Eq{nu_born_extended}. Substituting \Eq{nu_born_extended} into \Eq{Vbgnu_1_to_2}, we have the background-induced potential experienced by $2$ and sourced by $1$ as
\begin{equation}
\label{eq:nu_volume_potential}
V_{{\rm bg},\nu}^{h}\big|_{2\Leftarrow1}(\vecr)=
\int_{\calV_1}\dd^3\delta\vecx_1\,V_{{\rm W},1}(\delta\vecx_1)
\int_{\calV_2}\dd^3\delta\vecx_2\,V_{{\rm W},2}(\delta\vecx_2)\,
\Pi^{h}_{R,\nu}(0,\vecd)\,,
\end{equation}
with $\vecd$ given in \Eq{vecd_def}. Here, $\Pi^{h}_{R,\nu}(0,\vecd)$ is the retarded susceptibility of $\mathcal{O}_\nu$ at zero frequency~(Supp., Sec.~\ref{sm:real_time_formalism}), given by
\begin{equation}
\begin{aligned}
\Pi^{h}_{R,\nu}(\omega=0,\vecd) 
& = n_\nu^h\left(1-\frac{hk}{E_\nu}\right)
\Re\big[
e^{-i\veck\cdot\vecd}\,
\chi_h^\dagger
[G_\nu^{(+)}(\vecd)]_{LL}
\chi_h
\big] \\
& = -\frac{n_{\nu}^{h}(1-hk/E_\nu)}{4\pi d}
\bigg[
(E_\nu-hk \, \hat{\veck} \cdot \hat{\vecd} )
\cos(kd-\veck\cdot\vecd)
+\frac{h \, \hat{\veck} \cdot \hat{\vecd}}{d}
\sin(kd-\veck\cdot\vecd)
\bigg]\,.
\end{aligned}
\label{eq:Pi_R_nu}
\end{equation}
As a cross-check, we substitute \Eq{Pi_R_nu} into \Eq{nu_volume_potential} and symmetrize the resulting potential under $1 \leftrightarrow 2$.
This even part agrees exactly with the background-induced potential derived in Refs.~\cite{Ghosh:2022nzo,Blas:2022ovz,Ghosh:2024qai}. To derive the above retarded susceptibility in \Eq{Pi_R_nu}, we proceed in two steps. First, only the $2 \times 2$ left--left block $[G_\nu^{(+)}(\vecd)]_{LL}=\left(E_\nu+i\vecsigma\cdot\vecnabla_{\vecd}\right)G^{(+)}(\vecd)$ contributes, since the matter potential couples through $P_L$ and the target probes the left-chiral density $\nu^\dagger P_L\,\nu$. We then use the identity $\chi_h^\dagger\vecsigma\chi_h=h\,\veckhat$. We thus have the sum of the mutual neutrino forces,
\begin{equation}
\begin{aligned}
\vecF_{{\rm bg},\nu}^{h}\big|_{2\Leftarrow1}+\vecF_{{\rm bg},\nu}^{h}\big|_{1\Leftarrow2}
={}&-\int_{\calV_1}\dd^3\delta\vecx_1\,V_{{\rm W},1}(\delta\vecx_1)
\int_{\calV_2}\dd^3\delta\vecx_2\,V_{{\rm W},2}(\delta\vecx_2)\,
\vecnabla_{\vecd}\!\left[\Pi^{h}_{R,\nu}(0,\vecd)-\Pi^{h}_{R,\nu}(0,-\vecd)\right]\,.
\end{aligned}
\label{eq:nu_volume_force_sum}
\end{equation}

We now compute the interference term of the scattering force of neutrinos. We expand the scattered wave function in \Eq{nu_born_extended} in the far-field limit $\abs{\vecx} \rightarrow \infty$, and have $\sqrt{n_\nu^h}\,f_{\calA,\nu}^{h}(\veck',\veck)\times e^{i\abs{\veck}\abs{\vecx}-iE_\nu t}/\abs{\vecx}$. The four-component amplitude is
\begin{equation}
\label{eq:nu_extended_amplitude}
f_{\calA,\nu}^{h}(\veck',\veck)
=-\frac{1}{4\pi}\sqrt{\frac{E_\nu-hk}{2E_\nu}}\,
\begin{pmatrix}(E_\nu-\vecsigma\cdot\veck')\chi_h\\ m_\nu\chi_h\end{pmatrix}
\int_{\calV_\calA}\dd^3\delta\vecx_\calA\,V_{{\rm W},\calA}(\delta\vecx_\calA)\,
e^{-i(\veck'-\veck)\cdot(\vecx_\calA+\delta\vecx_\calA)}\,.
\end{equation}
In \Eq{nu_extended_amplitude}, the upper two components come from the left--left block $[G_\nu^{(+)}(\vecx)]_{LL}=\left(E_\nu+i\vecsigma\cdot\vecnabla_{\vecx}\right)G^{(+)}(\vecx)$, while the lower two components come from the right--left block $[G_\nu^{(+)}(\vecx)]_{RL}=m_\nu G^{(+)}(\vecx)$. Given \Eq{nu_extended_amplitude}, we have 
\bea
\label{eq:nu_sc_interference}
& \quad \, \Phi_\nu^h \int \dd \Omega' (\veck -\veck') \, \frac{\dd\sigma^{h}_{{\rm int},\nu}}{\dd\Omega'}\\
& = \Phi_\nu^h \int \dd \Omega' \, \frac{(E_\nu-hk)(E_\nu-hk\,\veckhat\cdot\hat{\veck}')}{8\pi^2}
\int_{\calV_1}\dd^3\delta\vecx_1\,V_{{\rm W},1}(\delta\vecx_1)
\int_{\calV_2}\dd^3\delta\vecx_2\,V_{{\rm W},2}(\delta\vecx_2)\,
\vecnabla_\vecd\sin[(\veck-\veck')\cdot\vecd]\,.
\eea
In \Eq{nu_sc_interference}, the interference contribution to the differential cross section is $\dd \sigma_{{\rm int},\nu}^h/\dd \Omega' = 2 \Re[(f_{1,\nu}^h)^\dagger f_{2,\nu}^h]$, and the neutrino flux is $\Phi_\nu^h = n_\nu^h \, k/E_\nu$. The left- and right-handed components contribute
$E_\nu^2+k^2-2hE_\nu k\,\veckhat\cdot\hat{\veck}'$
and $m_\nu^2$, respectively, to the squared norm of the spinor column,
giving $2E_\nu(E_\nu-hk\,\veckhat\cdot\hat{\veck}')$. Using the identity $\int\dd\Omega'\,\sin[(\veck-\veck')\cdot\vecd]
=4\pi\sin(\veck\cdot\vecd)\sin(kd)/(kd)$ and \Eq{Pi_R_nu}, we obtain the exchange-odd combination
\begin{equation}
\Pi^{h}_{R,\nu}(0,\vecd)-\Pi^{h}_{R,\nu}(0,-\vecd)
=-\frac{n_\nu^{h}k}{8\pi^2}\!\left(1-\frac{hk}{E_\nu}\right)
\int\dd\Omega'\,(E_\nu-hk\,\veckhat\cdot\hat{\veck}')\sin[(\veck-\veck')\cdot\vecd]\,.
\label{eq:nu_odd_angular}
\end{equation}
Therefore, the force sum in \Eq{nu_volume_force_sum} equals the interference contribution in \Eq{nu_sc_interference}, proving \Eq{main_momentum_equation} for neutrinos in the Born regime.

The momentum-balance identity \Eq{main_momentum_equation}, or \Eq{supp_momentum_equation}, also extends to neutrino forces beyond the Born approximation. The spinor structure complicates the algebra but leaves the momentum-conservation argument unchanged, so the
derivation follows the same steps as in the scalar case
in Supp., Sec.~\ref{sm:scalar}. The derivation uses the Dirac stress tensor
$T_\nu^{ji}=\Re\!\left[\nu^\dagger\alpha^j(-i\partial_i)\nu\right]$
and the optical theorem
$\sigma_{12,\nu}^h
=\int\dd\Omega'\,|f_{12,\nu}^{h}(\veck',\veck)|^2
=(4\pi/k) \Im\!\big[
u_h^\dagger(\veck)f_{12,\nu}^{h}(\veck,\veck)/\sqrt{2E_\nu}
\big]$ for elastic scattering. Here, $f_{12,\nu}^{h}$ is the full four-component two-body scattering amplitude. In the Born regime, for $kR_{1,2}\ll1$ and $r\gg R_{1,2}$, for an ultrarelativistic
negative-helicity neutrino beam, $E_\nu\gg m_\nu$ and $h=-1$, the potential in \Eq{nu_volume_potential} reduces to
\Eq{directednu} of the main text, with the macroscopic weak vector charge $g_{{\rm W},\calA}$ introduced in \Eq{directednu} of the main text defined by
$\int_{\calV_\calA}\dd^3\delta\vecx_\calA\,
V_{{\rm W},\calA}(\delta\vecx_\calA)
=\sqrt{2}\,\GF\,g_{{\rm W},\calA}$. Here, $g_{{\rm W},\calA}=g_V \times n_N\calV_\calA$, so the macroscopic weak vector charge equals the single-nucleon coupling $g_V$ multiplied by the total
number of nucleons.

For Dirac anti-neutrinos $\bar{\nu}$, the charge-conjugate Dirac equation replaces
\begin{equation}
\label{eq:neutrino_antineutrino_replace_supp}
V_{\rm W} P_L~(\text{neutrino})\;\longrightarrow\;-V_{\rm W} P_R~(\text{anti-neutrino}),
\end{equation}
in \Eq{Dirac_eq}, where the right-chiral projector operator $P_R=1-P_L$ and $V_{\rm W} = \sqrt{2} \, G_{\rm F} \, g_V \, n_N$, so the density response selects the right-right block. In the Born regime, at fixed energy, propagation direction, and number density,
we have
\begin{equation}
\label{eq:antineutrino_neutrino}
\Pi_{R,\bar\nu}^{h}(0,\vecd)
=\Pi_{R,\nu}^{-h}(0,\vecd)\,, \quad \quad V_{{\rm bg},\bar\nu}^{h}=V_{{\rm bg},\nu}^{-h}\,, \quad \quad \vecF_{{\rm bg},\bar\nu}^{h}=\vecF_{{\rm bg},\nu}^{-h}\,.
\end{equation}
Thus beams of positive-helicity anti-neutrinos ($h=+1$) and negative-helicity neutrinos ($h=-1$) with the same energy, direction, and number density induce the same directed force.

\section{Real-Time Formalism: In--Out versus In--In}\label{sm:real_time_formalism}

In this section, we derive Eqs.~\eqref{eq:ctp_response}--\eqref{eq:V_scalar_retarded} of the main text. We show that, in the Born regime, the \mbox{in--in} formalism reproduces the asymmetric background-induced potentials of Supp., Secs.~\ref{sm:scalar} and~\ref{sm:neutrino}, while the \mbox{in--out} prescription of the finite-density calculations~\cite{Horowitz:1993kw,Ferrer:1998ju,Ferrer:2000hm,Ghosh:2022nzo,Blas:2022ovz,Barbosa:2024pkl,Ghosh:2024qai,Grossman:2025cov,Cheng:2025fak} retains only their exchange-even part. We first introduce the finite-density propagator of these calculations and the retarded propagator that replaces its Feynman term in the force. We then derive the two formalisms and relate them in a general background. Finally, we evaluate both for scalars and for neutrinos, where their difference reduces to the position of one pole of the field propagator. Since the derivation relies only on time-dependent perturbation theory, we expect the same framework to apply to other background particles. For the directed response $2\Leftarrow1$, we write $\vecx=\vecx_2+\delta\vecx_2$ and $\vecy=\vecx_1+\delta\vecx_1$, so $\vecx-\vecy=\vecd$ as defined in \Eq{vecd_def}.

We start with the propagator of the background field at finite density used in Refs.~\cite{Horowitz:1993kw,Ferrer:1998ju,Ferrer:2000hm,Ghosh:2022nzo,Blas:2022ovz,Barbosa:2024pkl,Ghosh:2024qai,Grossman:2025cov,Cheng:2025fak}. This propagator is the time-ordered two-point function in the state of the background and follows from the mode expansion of the free fields. For a real scalar and for unpolarized Dirac neutrinos in a stationary and homogeneous background, it is given by
\bea
\label{eq:matter_propagator}
\langle T\,\phi(x)\,\phi(y)\rangle&=\int\dbar^4p\,e^{-ip\cdot(x-y)}\left\{\frac{i}{p^2-m_\phi^2+\ieps}+2\pi\delta(p^2-m_\phi^2)\left[\Theta(p^0)f_\phi(\vecp)+\Theta(-p^0)f_\phi(-\vecp)\right]\right\},\\
\langle T\,\nu(x)\,\bar\nu(y)\rangle&=\int\dbar^4p\,e^{-ip\cdot(x-y)}(\slashed{p}+m_\nu)\left\{\frac{i}{p^2-m_\nu^2+\ieps}-2\pi\delta(p^2-m_\nu^2)\left[\Theta(p^0)f_\nu(\vecp)+\Theta(-p^0)f_{\bar\nu}(-\vecp)\right]\right\},
\eea
where $T$ denotes time ordering, $\Theta$ is the Heaviside step function, $\,\dbar^np\equiv\dd^np/(2\pi)^n$, and $\epsilon\to0^+$. Here, $x=(t_x,\vecx)$ and $y=(t_y,\vecy)$, with $\tau=t_x-t_y$ and $\vecd=\vecx-\vecy$. The four-momentum $p=(p^0,\vecp)$ is an integration variable, distinct from the momentum $\veck$ of the incident wave, with $p\cdot(x-y)=p^0\tau-\vecp\cdot\vecd$ and $p^2=(p^0)^2-\abs{\vecp}^2$. In the second line, $\bar\nu=\nu^\dagger\beta$ and $\slashed{p}=\gamma^\mu p_\mu$. The function $f_\phi(\vecp)$ denotes the phase-space distribution of the scalar, with $\int\dbar^3\vecp\,f_\phi(\vecp)=n_\phi$, and $f_\nu$ and $f_{\bar\nu}$ denote those of neutrinos and anti-neutrinos per helicity state. In both lines of \Eq{matter_propagator}, the first term is the Feynman propagator in vacuum, while the second term is on shell and accounts for the quanta of the background. We refer to them as the Feynman term and the finite-density term. At negative frequency, the finite-density term arises from the occupied modes of momentum $-\vecp$ and carries their distribution. The opposite signs of this term in the two lines reflect the statistics of the two fields.

Each body couples to a bilinear of the field, $\Ophi=\phi^2/2$ or $\Onu=\nu_L^\dagger\nu_L$, so a loop of two such propagators connects the two bodies. The part of this loop that is linear in the background contains one Feynman term and one finite-density term. This is the loop with one Feynman propagator and one finite-density insertion of the main text, from which Refs.~\cite{Horowitz:1993kw,Ferrer:1998ju,Ferrer:2000hm,Ghosh:2022nzo,Blas:2022ovz,Barbosa:2024pkl,Ghosh:2024qai,Grossman:2025cov,Cheng:2025fak} obtain the pair potential. We show below, in Eqs.~\eqref{eq:bubble} and~\eqref{eq:nu_bubble}, that the mechanical force follows from the same loop, with the retarded propagator from the source to the target in place of the Feynman propagator. The retarded propagators of the two fields are
\bea
\label{eq:retarded_propagator}
\Theta(\tau)\,[\phi(x),\phi(y)]&=\int\dbar^4p\;e^{-ip\cdot(x-y)}\,\frac{i}{(p^0+\ieps)^2-\abs{\vecp}^2-m_\phi^2}\,,\\
\Theta(\tau)\,\{\nu(x),\bar\nu(y)\}&=\int\dbar^4p\;e^{-ip\cdot(x-y)}\,(\slashed{p}+m_\nu)\,\frac{i}{(p^0+\ieps)^2-\abs{\vecp}^2-m_\nu^2}\,.
\eea
These propagators vanish for $\tau<0$, describing the response at $x$ to an earlier disturbance at $y$. No finite-density term appears in \Eq{retarded_propagator}, since the commutator and the anticommutator of the free fields do not depend on the state. Because $(p^0+\ieps)^2\simeq(p^0)^2+2\ieps\,p^0$, the denominators in \Eq{retarded_propagator} are $p^2-m^2+\ieps$ at positive frequency, as in the Feynman term of \Eq{matter_propagator}, and $p^2-m^2-\ieps$ at negative frequency, with $m=m_\phi$ or $m_\nu$. Using the identity $1/(z\pm\ieps)={\rm P}(1/z)\mp i\pi\,\delta(z)$, where ${\rm P}$ denotes the principal value, we find that the fraction in \Eq{retarded_propagator} equals that of the Feynman term plus an on-shell term, $-2\pi\,\Theta(-p^0)\,\delta(p^2-m^2)$.

We now derive the two prescriptions. In the interaction picture,
body $\calA$ couples to the background through
$H_\calA(t)=\int_{\calV_\calA} \dd^3\vecy\,J_\calA(\vecy)\,\Ogen(t,\vecy)$,
where $J_\calA$ is its coupling profile. Specifically, we have
\bea
J_\calA(\vecy)=m^2_{{\rm M},\calA}(\vecy-\vecx_\calA)
\quad \text{(Scalar)},
\quad \quad 
J_\calA(\vecy)=V_{{\rm W},\calA}(\vecy-\vecx_\calA)
\quad \text{(Neutrino)}.
\eea

We first consider the \mbox{in--out} formalism, which computes the amplitude 
\bea
\langle{\rm out}|\,T\exp\relax[-i\int\dd t\,(H_1+H_2)]\,|{\rm in}\rangle
\eea
for the background to evolve into a prescribed final state, with all operators on a single time-ordered branch, as shown in \Fig{contour}(a). In vacuum, static bodies that are present for a time $\Delta t$ cannot excite the field, so $|{\rm out}\rangle=|{\rm in}\rangle=|0\rangle$ and the amplitude is a pure phase $e^{-i\,\Delta E\,\Delta t}$, where $\Delta E$ denotes the shift of the vacuum energy. The part of $\Delta E$ that is bilinear in $J_1$ and $J_2$ is the potential between the two bodies. At second order, the exponent $-i\,\Delta E\,\Delta t$ contains the bilinear term $-\int\dd^4x\,\dd^4y\,J_2(\vecx)\,J_1(\vecy)\,\langle T\,\Ogen(x)\,\Ogen(y)\rangle_c$, where $\langle AB\rangle_c\equiv\langle AB\rangle-\langle A\rangle\langle B\rangle$ denotes the connected part. In a stationary and homogeneous state, the correlator depends only on $\tau$ and $\vecd$. One time integral then gives $\Delta t$, while the other gives the zero-frequency kernel $\Pi(\omega=0,\vecd)\equiv\int\dd\tau\,\Pi(\tau,\vecd)$ of the main text. The potential is therefore the zero-frequency kernel of $-i\,\langle T\,\Ogen(x)\,\Ogen(y)\rangle_c$, integrated over the two bodies with the weights $J_2(\vecx)$ and $J_1(\vecy)$. In vacuum, it is real, like $\Delta E$. This is the vacuum prescription of the main text.

At finite density, Refs.~\cite{Horowitz:1993kw,Ferrer:1998ju,Ferrer:2000hm,Ghosh:2022nzo,Blas:2022ovz,Barbosa:2024pkl,Ghosh:2024qai,Grossman:2025cov,Cheng:2025fak} follow the same prescription in the state of the background, $|{\rm out}\rangle=|{\rm in}\rangle$, with the propagators in \Eq{matter_propagator}. The background does not return to its initial state, because the bodies scatter its quanta. The amplitude to remain in $|{\rm in}\rangle$ then also decays, $\Delta E\to\Delta E-i\,\Gamma/2$, where $\Gamma$ denotes the scattering rate, and the zero-frequency kernel becomes complex. Refs.~\cite{Ghosh:2022nzo,Grossman:2025cov,Ghosh:2024qai} retain the real part of the kernel as the pair potential,
\bea
\label{eq:V_inout}
& V^{\text{in--out}}=\int_{\calV_2} \dd^3\vecx\,J_2(\vecx)\int_{\calV_1} \dd^3\vecy\,J_1(\vecy)\;\Re\,\Pi_F(\omega=0,\vecx-\vecy)\,,\\
&\Pi_F(x,y)\equiv-i\,\langle T\,\Ogen(x)\,\Ogen(y)\rangle_c\,.
\eea
Time ordering treats the two operators symmetrically, $\Pi_F(\tau,\vecd)=\Pi_F(-\tau,-\vecd)$, so $\Pi_F(\omega=0,\vecd)$ is even in $\vecd$. In any state, this potential does not distinguish the source from the target.

In contrast, the force on body $2$ is the expectation value of $-\vecnabla_{\vecx_2}H_2$ in the state $|{\rm in}\rangle$ of the background. This state is a plane wave or a beam specified in the past, and no condition is imposed on its future. At Born order, the part of this force induced by body $1$ is $-\vecnabla_{\vecx_2}\Vbg{2\Leftarrow1}$. Here, $\Vbg{2\Leftarrow1}=\delta_1\langle H_2\rangle=\int_{\calV_2}\dd^3\vecx\,J_2(\vecx)\,\delta_1\langle\Ogen(x)\rangle$ is the potential in Eqs.~\eqref{eq:Vbgphi_1_to_2} and~\eqref{eq:Vbgnu_1_to_2}, and $\delta_1\langle\Ogen(x)\rangle$ denotes the change that body $1$ induces in the expectation value of $\Ogen$ at a point $x$ inside body $2$. With the coupling $H_1$ of the source, we have
\bea
& \langle\Ogen(x)\rangle=\langle{\rm in}|\,U^\dagger\,\Ogen(x)\,U\,|{\rm in}\rangle, \\
& \text{with \,\, $U=T\exp\relax[-i\int_{-\infty}^{t_x}\dd t\,H_1(t)]$.}
\eea
In this expression, $U$ evolves the state forward in time up to $t_x$, where $\Ogen$ is measured, and $U^\dagger$ evolves it back. The two factors correspond to the forward~($+$) and backward~($-$) branches of the closed time contour in \Fig{contour}(b)~\cite{Schwinger:1960qe,Keldysh:1964ud,Chou:1984es,Landsman:1986uw}, and no final state appears. Expanding $U$ and $U^\dagger$ to first order in $H_1$, we have
\bea
\label{eq:kubo_supp}
\delta_1\langle\Ogen(x)\rangle
&=-i\int_{-\infty}^{t_x}\dd t_y\,\big\langle[\Ogen(x),H_1(t_y)]\big\rangle
=\int\dd^4y\,\Pi_R(x,y)\,J_1(\vecy)\,,\\
\Pi_R(x,y)&\equiv-i\,\Theta(t_x-t_y)\,\big\langle[\Ogen(x),\Ogen(y)]\big\rangle\,,
\eea
where $\Pi_R$ is the retarded susceptibility of the main text. This is the Kubo formula in \Eq{kubo}. The two terms of the commutator are the two source insertions in \Fig{contour}(b). The term $-i\langle\Ogen(x)\,\Ogen(y)\rangle$ arises from $U$, with the source on the $+$ branch, while $+i\langle\Ogen(y)\,\Ogen(x)\rangle$ arises from $U^\dagger$, with the source on the $-$ branch.

The correlators of the two formalisms are components of the contour-ordered correlator $\Pi_{ab}(x,y)$ defined in the main text, where $a$ and $b$ label the branches of $x$ and $y$. An operator on the $-$ branch is later along the contour and stands to the left of any operator on the $+$ branch. The four components are
\bea
\label{eq:contour_components}
\Pi_{-+}(x,y)&=\langle\Ogen(x)\,\Ogen(y)\rangle_c\,, &\quad\quad
\Pi_{++}(x,y)&=\langle T\,\Ogen(x)\,\Ogen(y)\rangle_c=\Theta(\tau)\,\Pi_{-+}(x,y)+\Theta(-\tau)\,\Pi_{+-}(x,y)\,,\\
\Pi_{+-}(x,y)&=\langle\Ogen(y)\,\Ogen(x)\rangle_c\,, &\quad\quad
\Pi_{--}(x,y)&=\langle\bar T\,\Ogen(x)\,\Ogen(y)\rangle_c=\Theta(\tau)\,\Pi_{+-}(x,y)+\Theta(-\tau)\,\Pi_{-+}(x,y)\,,
\eea
where $T$ ($\bar T$) places later times to the left (right). The \mbox{in--out} prescription involves only $\Pi_F=-i\,\Pi_{++}$. In the \mbox{in--in} expectation value, we assign the observable at $x$, at the turning point of the contour, to the $+$ branch, while the source at $y$ contributes on both branches with opposite signs. We thus recover \Eq{ctp_response}, $-i\,(\Pi_{++}-\Pi_{+-})=-i\,\Theta(\tau)\,\langle[\Ogen(x),\Ogen(y)]\rangle=\Pi_R$. For $t_y>t_x$, the two components coincide and cancel, so a source in the future does not contribute. The two formalisms thus differ in the contour component, as stated in the main text.

For static bodies in a stationary and homogeneous background, the time integral in \Eq{kubo_supp} gives the zero-frequency kernel, and we have
\bea
\label{eq:V_inin}
\Vbg{2\Leftarrow1}=\int_{\calV_2} \dd^3\vecx\,J_2(\vecx)\int_{\calV_1} \dd^3\vecy\,J_1(\vecy)\;\Pi_R(\omega=0,\vecx-\vecy)\,.
\eea
The background-dependent part of \Eq{V_inin} is \Eq{Vbgphi_1_to_2_supp} for scalars and \Eq{nu_volume_potential} for neutrinos, reducing to \Eq{V_scalar_retarded} of the main text for point-like scalar charges. Comparing Eqs.~\eqref{eq:V_inin} and~\eqref{eq:V_inout}, we find that the two prescriptions differ by the replacement of $\Pi_R$ by $\Re\,\Pi_F$.

The two correlators are related in any state. Writing each product of the two operators in \Eq{contour_components} as half the sum of their commutator and anticommutator, we have
\bea
\label{eq:PiF_PiR}
\Pi_F(x,y)=\frac{1}{2}\,\big[\Pi_R(x,y)+\Pi_R(y,x)\big]-\frac{i}{2}\,\big\langle\{\Ogen(x),\Ogen(y)\}\big\rangle_c\,.
\eea
Here, $\Pi_R(y,x)$ is the advanced response, with the roles of the source and the target exchanged. For a Hermitian operator $\Ogen$, both $\Pi_R$ and the expectation value of the anticommutator are real, so $\Re\,\Pi_F$ is the time-symmetric response, half retarded and half advanced. Integrating the real part of \Eq{PiF_PiR} over $\tau$, with $\Pi_R(y,x)=\Pi_R(-\tau,-\vecd)$, we obtain \Eq{lemma}. Substituting it into \Eq{V_inout}, we find that the term with $\Pi_R(\omega=0,-\vecd)$ is \Eq{V_inin} with the two bodies exchanged, $\Vbg{1\Leftarrow2}$. The \mbox{in--out} prescription thus returns the exchange-even part of the directed potential in \Eq{V_even_odd}, $V^{\text{in--out}}=\Vbgeven{}$. This derivation does not rely on thermal equilibrium, on the statistics of the background, or on the particle species. The two prescriptions agree when $\Pi_R(\omega=0,\vecd)$ is even in $\vecd$, as in vacuum, and differ in a directional background.

We now evaluate $\Pi_R$ and $\Pi_F$ for scalars and trace their difference to the field propagator. The commutator of the free field is a \mbox{c-number}, so $[\Ophi(x),\Ophi(y)]=[\phi(x),\phi(y)]\times\{\phi(x),\phi(y)\}/2$, and the retarded susceptibility factorizes into a propagator and a correlation function. In the time-ordered correlator, Wick's theorem with the propagator in \Eq{matter_propagator} gives a term of the same structure, the cross term between its Feynman term and its finite-density term. Retaining only the background-dependent contributions, as in the main text, we have
\bea
\label{eq:bubble}
\Pi_{R,\phi}(x,y)&=D_R(x,y)\,\langle\phi(x)\,\phi(y)\rangle_{\rm bg}\,, &\quad\quad
D_R(x,y)&\equiv-i\,\Theta(\tau)\,[\phi(x),\phi(y)]\,,\\
\Pi_{F,\phi}(x,y)&\supset D_F(x,y)\,\langle\phi(x)\,\phi(y)\rangle_{\rm bg}\,, &\quad\quad
D_F(x,y)&\equiv-i\,\langle T\,\phi(x)\,\phi(y)\rangle_{\rm vac}\,,
\eea
where $D_R$ and $D_F$ denote the retarded and Feynman propagators of the scalar field, and $\langle\phi(x)\,\phi(y)\rangle_{\rm bg}\equiv\langle\phi(x)\,\phi(y)\rangle-\langle\phi(x)\,\phi(y)\rangle_{\rm vac}$ denotes the correlation function of the background. In terms of Eqs.~\eqref{eq:matter_propagator} and~\eqref{eq:retarded_propagator}, $iD_F$ is the Feynman term, $\langle\phi(x)\,\phi(y)\rangle_{\rm bg}$ is the finite-density term, and $iD_R$ is the retarded propagator. The first line of \Eq{bubble} is the closed-time-path bubble of the main text, and the second line is the loop with one Feynman propagator and one finite-density insertion. The two lines differ only in the propagator, by $D_R(x,y)-D_F(x,y)=i\,\langle\phi(y)\,\phi(x)\rangle_{\rm vac}$, which arises from the on-shell term found below \Eq{retarded_propagator}. Multiplied by $\langle\phi(x)\,\phi(y)\rangle_{\rm bg}$, this difference is the part of $i\,\Pi_{+-}$ that is linear in the background, where $i\,\Pi_{+-}$ is the contribution of the backward branch in \Eq{ctp_response}. The term not shown in $\Pi_{F,\phi}$ is the product of two finite-density terms, $-(i/2)\,\langle\phi(x)\,\phi(y)\rangle_{\rm bg}^2$, of second order in the background. In any state, the background-dependent terms not shown are imaginary and do not contribute to \Eq{V_inout}, because \Eq{PiF_PiR} fixes the real part of $\Pi_{F,\phi}$ in terms of $\Pi_{R,\phi}$, which is linear in the background.

The incident wave of the main text, $\phi=\Re[e^{-iE_\phi t}\,\psiinc(\vecx)]$, occupies a single mode of momentum $\veck$, with the distribution $f_\phi(\vecp)=(2\pi)^3\,n_\phi\,\delta^3(\vecp-\veck)$ and $n_\phi=E_\phi\abs{\psi_0}^2/2$. Substituting this distribution into the finite-density term of \Eq{matter_propagator}, we have $\langle\phi(x)\,\phi(y)\rangle_{\rm bg}=(\abs{\psi_0}^2/2)\cos(E_\phi\tau-\veck\cdot\vecd)$. This expression equals the product $\phi(x)\,\phi(y)$ of the wave averaged over time at fixed $\tau$. The part removed by the average oscillates at the frequency $2E_\phi$ and does not contribute to the static potential. The correlation function contains the two frequency components $e^{\mp iE_\phi t}$ of the real wave. For static bodies, the time integral in $\Pi_{R,\phi}(\omega=0,\vecd)$ selects the propagator at the two frequencies $\pm E_\phi$,
\bea
\label{eq:static_bubble}
\Pi_{R,\phi}(\omega=0,\vecd)=\frac{\abs{\psi_0}^2}{4}\left[e^{-i\veck\cdot\vecd}\,D_R(E_\phi,\vecd)+e^{i\veck\cdot\vecd}\,D_R(-E_\phi,\vecd)\right]\,,
\eea
where $D(p^0,\vecd)\equiv\int\dd\tau\,e^{ip^0\tau}\,D(\tau,\vecd)$ for either propagator. The corresponding term of $\Pi_{F,\phi}(\omega=0,\vecd)$ is the same expression with $D_F$ in place of $D_R$. In the first term of \Eq{static_bubble}, the positive-frequency component $e^{-iE_\phi t_y}$ of the wave drives the source at $y$, and in the second term the negative-frequency component $e^{+iE_\phi t_y}$ does.

\begin{figure}[t!]
\label{fig:poles}
\centering
\includegraphics[width=0.964\textwidth]{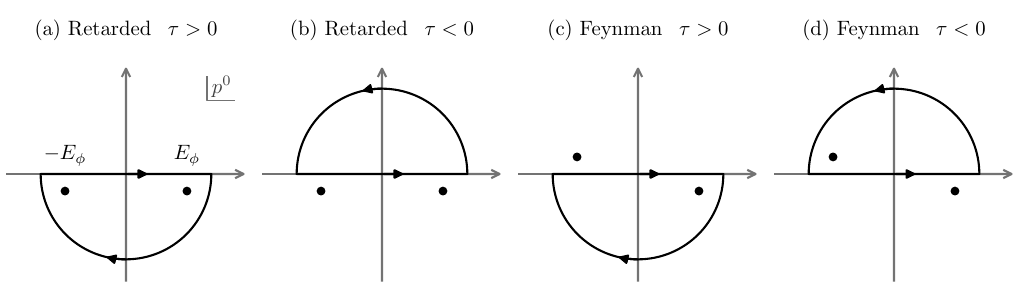}
\caption{Poles of the retarded propagator $D_R$ [(a), (b)] and of the Feynman propagator $D_F$ [(c), (d)] in the complex $p^0$ plane, for $\abs{\vecp}=k$. The contour along the real axis is closed in the lower half-plane for $\tau>0$ and in the upper half-plane for $\tau<0$.}
\end{figure}

Before evaluating the two propagators at these frequencies, we compare their poles. Both propagators are Green's functions of the Klein--Gordon equation, $(-\partial_{t_x}^2+\nabla_{\vecx}^2-m_\phi^2)\,D(x,y)=\delta^4(x-y)$, with different boundary conditions. The integrands of $D_F$ and $D_R$ in Eqs.~\eqref{eq:matter_propagator} and~\eqref{eq:retarded_propagator} have poles at $p^0=\pm E_{\vecp}$, with $E_{\vecp}=(\abs{\vecp}^2+m_\phi^2)^{1/2}$, displaced by the $\ieps$ prescription to $p^0=\pm E_{\vecp}-\ieps$ for $D_R$ and to $p^0=\pm(E_{\vecp}-\ieps)$ for $D_F$. In \Fig{poles}, we show the poles for $\abs{\vecp}=k$, where they coincide with the frequencies $\pm E_\phi$ supplied by the wave. We close the contour of the $p^0$ integral in the half-plane where $e^{-ip^0\tau}$ decays, the lower one for $\tau>0$ and the upper one for $\tau<0$. Both poles of $D_R$ lie below the real axis. The contour encloses them for $\tau>0$, as shown in \Fig{poles}(a), and not for $\tau<0$, as shown in \Fig{poles}(b), so $D_R$ vanishes before the source acts. The Feynman propagator differs only in its negative-frequency pole, which lies above the real axis. The contour then encloses one pole for either sign of $\tau$, the positive-frequency pole for $\tau>0$ in \Fig{poles}(c) and the negative-frequency pole for $\tau<0$ in \Fig{poles}(d). The Feynman propagator thus carries positive frequencies forward in time, as the retarded propagator does, while it carries negative frequencies backward in time.

Setting $p^0=\pm E_\phi$ in the integrands of Eqs.~\eqref{eq:matter_propagator} and~\eqref{eq:retarded_propagator}, we have
\bea
\label{eq:onshell}
D_R(\pm E_\phi,\vecd)=\int\dbar^3\vecp\;\frac{e^{i\vecp\cdot\vecd}}{k^2-\abs{\vecp}^2\pm\ieps}=-\frac{e^{\pm ikd}}{4\pi d}\,,
\quad\quad
D_F(\pm E_\phi,\vecd)=\int\dbar^3\vecp\;\frac{e^{i\vecp\cdot\vecd}}{k^2-\abs{\vecp}^2+\ieps}=-\frac{e^{ikd}}{4\pi d}\,,
\eea
where $d=\abs{\vecd}$. The sign of $\ieps$ selects the spherical wave. As noted below \Eq{retarded_propagator}, this sign equals that of the frequency for $D_R$, while it is positive at both frequencies for $D_F$. The retarded propagator pairs the component $e^{-iE_\phi t}$ of the wave with $e^{+ikd}$ and the component $e^{+iE_\phi t}$ with $e^{-ikd}$, carrying both into outgoing waves, $e^{\mp i(E_\phi t-kd)}$. The Feynman propagator instead makes the negative-frequency component incoming. This component, $e^{+iE_\phi t}$, is paired with $e^{+ikd}$, which gives a spherical wave that converges on the source, as expected for propagation backward in time. In terms of \Fig{poles}, a pole below the real axis gives an outgoing wave at its frequency, and a pole above it gives an incoming one. Substituting \Eq{onshell} into \Eq{static_bubble}, we obtain
\bea
\label{eq:Pi_static}
\Pi_{R,\phi}(\omega=0,\vecd)&=\frac{\abs{\psi_0}^2}{4}\left[e^{-i\veck\cdot\vecd}\,G^{(+)}(\vecd)+{\rm c.c.}\right]
=-\frac{\abs{\psi_0}^2}{8\pi}\,\frac{\cos(kd-\veck\cdot\vecd)}{d}\,,\\
\Pi_{F,\phi}(\omega=0,\vecd)&\supset\frac{\abs{\psi_0}^2}{4}\left[e^{-i\veck\cdot\vecd}\,G^{(+)}(\vecd)+(\vecd\to-\vecd)\right]
=-\frac{\abs{\psi_0}^2}{8\pi}\,\frac{e^{ikd}\cos(\veck\cdot\vecd)}{d}\,,
\eea
where $G^{(+)}(\vecd)=D_R(E_\phi,\vecd)$ is the outgoing Green's function in \Eq{G_plus}.

The first line of \Eq{Pi_static} is \Eq{PiR_phi_supp}, giving the directed potential in \Eq{V_12_21_phi_concrete} of the main text. The product $\abs{\psi_0}^2\,e^{-i\veck\cdot\vecd}\,G^{(+)}(\vecd)=\psiinc^*(\vecx)\,G^{(+)}(\vecx-\vecy)\,\psiinc(\vecy)$ is the interference between the incident wave and the wave scattered at $\vecy$ in \Eq{psi_born_1st_order}. The Kubo formula in \Eq{kubo_supp} therefore reproduces the Born scattering of the incident wave by body $1$, $\delta_1\langle\Ophi\rangle=(1/4)\times2\Re[\psiinc^*\,\psisc|_1]$. In the second line, the exchange of source and target replaces the complex conjugate. The real part of the second line is $-\abs{\psi_0}^2\cos(kd)\cos(\veck\cdot\vecd)/(8\pi d)$, where $\Re\,G^{(+)}(\vecd)=-\cos(kd)/(4\pi d)$, half outgoing and half incoming, appears in place of the outgoing wave $G^{(+)}(\vecd)$ of the retarded response. Using the identity $2\cos(kd)\cos(\veck\cdot\vecd)=\cos(kd-\veck\cdot\vecd)+\cos(kd+\veck\cdot\vecd)$, we recover the source--target average in \Eq{lemma}. The potential of Ref.~\cite{Grossman:2025cov} is consequently $\Vphi{\rm even}$. In the momentum-space loop of the finite-density calculations, the propagator in the two terms of \Eq{static_bubble} has the momenta $\vecq\pm\veck$ and the denominators $k^2-\abs{\vecq\pm\veck}^2$, where $\vecq$ denotes the momentum transfer conjugate to $\vecd$, and the two prescriptions differ in the sign of $\ieps$ in the second term.

The response omitted by the \mbox{in--out} prescription is the on-shell scattering of the background quanta. Both lines of \Eq{Pi_static} contain $\cos(kd)\cos(\veck\cdot\vecd)/d$ and differ in the terms with $\sin(kd)/d$. These terms are the on-shell parts of the propagators, which arise from $\delta(z)$ in the identity below \Eq{retarded_propagator} and have opposite signs for $D_R$ and $D_F$ at negative frequency. The function $\sin(kd)/(kd)=\int\dd\Omega'\,e^{i\veck'\cdot\vecd}/(4\pi)$ is a superposition of plane waves with $\abs{\veck'}=k$, quanta on the mass shell. In $\Pi_{R,\phi}$, it multiplies $\sin(\veck\cdot\vecd)$, giving a response that is real and odd in $\vecd$. Using the identity below \Eq{Flux_int_sca}, we have
\bea
\label{eq:PiR_odd_scalar}
\Pi_{R,\phi}(\omega=0,\vecd)-\Pi_{R,\phi}(\omega=0,-\vecd)=-\frac{\abs{\psi_0}^2\,k}{16\pi^2}\int\dd\Omega'\,\sin[(\veck-\veck')\cdot\vecd]\,,
\eea
which is an integral over the directions of the momentum $\veck'$ of the elastically scattered quantum. Taking the negative gradient of \Eq{PiR_odd_scalar} and integrating over the two bodies, we recover the momentum-transfer rate of the two-center interference in \Eq{Flux_int_sca}. This is the force sum in \Eq{F1to2_plus_F2to1}, reducing to \Eq{scalarsum} of the main text for point-like bodies. The time-ordered potential thus omits exactly the part of the response that transfers momentum from the background to the pair. The response of the mode $\veck$ at $-\vecd$ equals that of the mode $-\veck$ at $\vecd$. The exchange-odd response therefore cancels in an incoherent background with an inversion-symmetric distribution, $f_\phi(\veck)=f_\phi(-\veck)$.

In $\Pi_{F,\phi}$, the function $\sin(kd)/(kd)$ multiplies $i\cos(\veck\cdot\vecd)$ instead, entering only the imaginary part discarded in \Eq{V_inout}. Using the identity $\int\dd\Omega'\,\cos[(\veck-\veck')\cdot\vecd]=4\pi\cos(\veck\cdot\vecd)\sin(kd)/(kd)$, we find that this part, integrated over the two bodies, is $-(\Phi_\phi/2)\int\dd\Omega'\,\dd\sigma_{{\rm int},\phi}/\dd\Omega'$. This is the two-center part of $-\Gamma/2$, with $\Gamma=\Phi_\phi\,\sigma_{12}$ for the pair.

The same steps apply to neutrinos, with $\Onu = \nu^\dagger P_L\,\nu$. The anticommutator $\{\nu(x),\nu^\dagger(y)\}$ of the free field is a \mbox{c-number} and $\{\nu(x),\nu(y)\}=0$, so $[\Onu(x),\Onu(y)]=\nu^\dagger(x)\,P_L\,\{\nu(x),\nu^\dagger(y)\}\,P_L\,\nu(y)-{\rm h.c.}$, and the retarded susceptibility is again linear in the background. The incident beam of Supp., Sec.~\ref{sm:neutrino} occupies a single mode of helicity $h/2$, with $\langle\nu^\dagger(x)\,M\,\nu(y)\rangle_{\rm bg}=[\nu^{h}_{\rm inc}(x)]^\dagger M\,\nu^{h}_{\rm inc}(y)$ for any $4\times4$ matrix $M$. In analogy with the scalar result in \Eq{bubble}, we then have
\bea
\label{eq:nu_bubble}
\Pi^{h}_{R,\nu}(x,y)&=\big[\nu^{h}_{\rm inc}(x)\big]^\dagger\,P_L\,S_R(x,y)\,P_L\,\nu^{h}_{\rm inc}(y)+{\rm c.c.}\,,\\
\Pi^{h}_{F,\nu}(x,y)&\supset\big[\nu^{h}_{\rm inc}(x)\big]^\dagger\,P_L\,S_F(x,y)\,P_L\,\nu^{h}_{\rm inc}(y)+(x\leftrightarrow y)\,,
\eea
where $S_R(x,y)\equiv-i\,\Theta(\tau)\,\{\nu(x),\nu^\dagger(y)\}$ and $S_F(x,y)\equiv-i\,\langle T\,\nu(x)\,\nu^\dagger(y)\rangle_{\rm vac}$ denote the $4\times4$ retarded and Feynman propagators of the free Dirac field. In terms of the second lines of Eqs.~\eqref{eq:matter_propagator} and~\eqref{eq:retarded_propagator}, $iS_F\,\beta$ is the Feynman term and $iS_R\,\beta$ is the retarded propagator. For the single mode, the spin sum $\slashed{p}+m_\nu=\sum_{h'}u_{h'}\bar u_{h'}$ in the finite-density term reduces to $u_h\bar u_h$, so we have $\langle T\,\nu(x)\,\nu^\dagger(y)\rangle=iS_F(x,y)-\nu^{h}_{\rm inc}(x)\,[\nu^{h}_{\rm inc}(y)]^\dagger$. Wick's theorem then gives $\langle T\,\Onu(x)\,\Onu(y)\rangle_c=-{\rm Tr}\,[P_L\,\langle T\,\nu(x)\,\nu^\dagger(y)\rangle\,P_L\,\langle T\,\nu(y)\,\nu^\dagger(x)\rangle]$, where the minus sign is that of the closed fermion loop. The part linear in the beam gives the second line of \Eq{nu_bubble}, the loop with one Feynman propagator and one finite-density insertion, while the part of second order contributes the imaginary term $i\,[(\nu^{h}_{\rm inc})^\dagger P_L\,\nu^{h}_{\rm inc}]^2$ to $\Pi^{h}_{F,\nu}$. The first line is the closed-time-path bubble. In both terms of the first line, the propagation is retarded from the source at $y$ to the target at $x$. The second term of the first line contains $[S_R(x,y)]^\dagger$, while that of the second line contains $S_F(y,x)$. Using $(\slashed{p}+m_\nu)\,\beta=p^0+\vecalpha\cdot\vecp+\beta\,m_\nu$, we obtain $S_{R,F}=(i\partial_{t_x}-i\vecalpha\cdot\vecnabla_{\vecx}+\beta\,m_\nu)\,D_{R,F}$, with $m_\phi \rightarrow m_\nu$, so both propagators have the poles of \Fig{poles}, with $E_\phi \rightarrow E_\nu$.

The incident mode contains only the positive frequency $E_\nu$, where both propagators equal the outgoing Green's function in \Eq{nu_dirac_green}, $S_R(E_\nu,\vecd)=S_F(E_\nu,\vecd)=G^{(+)}_\nu(\vecd)$. After the integration over $\tau$, we obtain
\bea
\label{eq:nu_static}
\Pi^{h}_{R,\nu}(\omega=0,\vecd)&=\frac{n_\nu^h}{2}\left(1-\frac{hk}{E_\nu}\right)\left[e^{-i\veck\cdot\vecd}\,\chi_h^\dagger\,[G^{(+)}_\nu(\vecd)]_{LL}\,\chi_h+{\rm c.c.}\right]\,,\\
\Pi^{h}_{F,\nu}(\omega=0,\vecd)&\supset\frac{n_\nu^h}{2}\left(1-\frac{hk}{E_\nu}\right)\left[e^{-i\veck\cdot\vecd}\,\chi_h^\dagger\,[G^{(+)}_\nu(\vecd)]_{LL}\,\chi_h+(\vecd\to-\vecd)\right]\,,
\eea
with the spinor $\chi_h$ and the left--left block $[G^{(+)}_\nu]_{LL}$ of Supp., Sec.~\ref{sm:neutrino}. The prefactor arises from the left-chiral component of the incident spinor, $P_L\,u_h$. The first line of \Eq{nu_static} is \Eq{Pi_R_nu}. The Kubo formula again reproduces the Born scattering of the beam by body $1$, $\delta_1\langle\Onu\rangle_h=2\Re[(\nu^{h}_{\rm inc})^\dagger P_L\,\nu^{h}_{\rm sc}|_1]$. The two lines differ in their second terms, where the conjugate wave $[\nu^{h}_{\rm inc}(y)]^\dagger\propto e^{+iE_\nu t_y}$ drives the source at $y$, as the negative-frequency component of the real scalar wave does. In the first line, this term contains $[G^{(+)}_\nu(\vecd)]^\dagger\propto e^{-ikd}$, an outgoing wave at this frequency, and in the second line it contains $G^{(+)}_\nu(-\vecd)\propto e^{+ikd}$, an incoming wave. The real part of the second line is $[\Pi^{h}_{R,\nu}(0,\vecd)+\Pi^{h}_{R,\nu}(0,-\vecd)]/2$, in accordance with \Eq{lemma}. The pair potential of Refs.~\cite{Ghosh:2022nzo,Blas:2022ovz,Ghosh:2024qai} is therefore the exchange average of the two directed neutrino potentials in \Eq{nu_volume_potential}, explaining the cross-check below \Eq{Pi_R_nu}, while the omitted exchange-odd part is the on-shell response in \Eq{nu_odd_angular}.

\section{Two-Sphere T-Matrix Method and Lattice Simulations}\label{sm:tmatrix_lattice}

\begin{figure}[t]
\label{fig:sm_coupling_scan}
\centering
\includegraphics[width=1\textwidth]{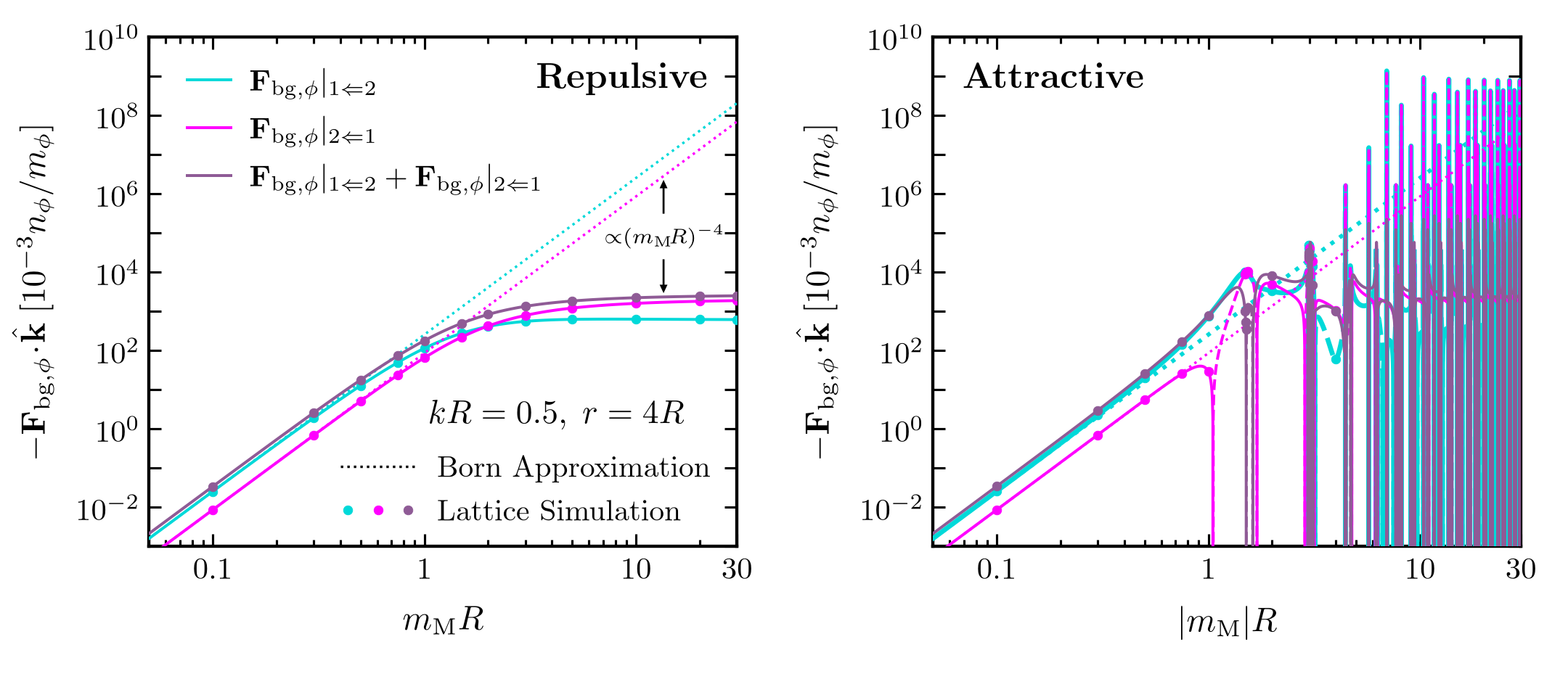}
\caption{Coupling dependence of the force magnitude for incidence along $+x$ at $kR=0.5$ and $r=4R$. Solid (dashed) curves show the two-sphere T-matrix results for $\vecF_{{\rm bg},\phi}$ antiparallel (parallel) to $\veck$. Dotted curves give the finite-sphere Born results, and symbols the lattice results. {\bf Left.} For repulsive coupling with $\mM R\gtrsim1$, screening suppresses the forces relative to the Born prediction, but both remain directed opposite to $\veck$. {\bf Right.} For attractive coupling with $\abs{\mM}R\gtrsim1$, similar screening suppresses the forces away from resonance peaks without eliminating non-reciprocity. The net non-reciprocal force can be resonantly enhanced.}
\end{figure}

Beyond the Born approximation, we use two methods to calculate the background-induced forces for scalars: the two-sphere multiple-scattering T-matrix formalism and real-time lattice simulations. Here we solve the scattering problem for two spheres of radii $R_1$ and $R_2$, centered at $\vecx_1$ and $\vecx_2$. We assume that the spheres do not overlap, so $r = \abs{\vecx_2-\vecx_1}>R_1+R_2$. The matter-induced mass squared takes the constant values $m_{{\rm M},1}^2$ and $m_{{\rm M},2}^2$ inside spheres $1$ and $2$, respectively.

We start with the T-matrix formalism borrowed from electromagnetism and acoustics~\cite{waterman1965matrix,liang1967scattering,peterson1973t,gaunaurd1995acoustic,gumerov2002computation}. We choose parallel coordinate axes at the centers of spheres $1$ and $2$, with the $z$-axis along $\vecr = \vecx_2 - \vecx_1$ and $\veck$ in the $xz$-plane. We denote the direction of $\vecx-\vecx_\calA$ by $\Omega_\calA$, where $\calA = 1,2$. For sphere $\calA$, the regular and outgoing partial waves are $j_l(k\abs{\vecx-\vecx_\calA})\,Y_{lm}(\Omega_\calA)$ and $h_l(k\abs{\vecx-\vecx_\calA})\,Y_{lm}(\Omega_\calA)$, where $j_l$ is the spherical Bessel function and $h_l\equiv h_l^{(1)}$ is the outgoing spherical Hankel function. As in the main text, $(\BigPsiinc|_\calA)_{lm}$ denotes the coefficients of the incident wave $\psiinc$ in the regular partial waves centered on sphere $\calA$. Specifically, the incident wave can be written as
\bea
& \psiinc = |\psi_0| \, e^{i \veck \cdot \vecx} = \sum_{l=0}^\infty \sum_{m=-l}^{+l} \, (\BigPsiinc|_\calA)_{lm} \, j_l(k\abs{\vecx-\vecx_\calA})\, Y_{lm}(\Omega_\calA),\\
& \text{where \quad \quad $(\BigPsiinc|_\calA)_{lm} = 4\pi i^l \, \abs{\psi_0}\,e^{i\veck\cdot\vecx_\calA}\,Y_{lm}^*(\hat{\veck})$}.
\eea
For an isolated sphere $\calA$ in the scalar background, we have $\BigPsisca|_\calA=\mathbb{T}_\calA\BigPsiinc|_\calA$, where $\mathbb{T}_\calA$ is the T-matrix of sphere $\calA$ and maps regular coefficients to outgoing coefficients $\BigPsisca|_\calA$. In the two-sphere system, the wave scattered by the other sphere $\calB \neq \calA$ also contributes to the incident field at sphere $\calA$. The translation matrix $\mathbb{S}_{\calA\calB}$ re-expands the wave scattered by $\calB$ in regular partial waves centered on $\calA$, with coefficients $\mathbb{S}_{\calA\calB}\BigPsisca|_\calB$. The resulting coupled equations, \Eq{T_matrix_twosphere} of the main text, are shown here in matrix form
\bea
\begin{pmatrix}
    I & -\mathbb{T}_1\mathbb{S}_{12} \\
    -\mathbb{T}_2\mathbb{S}_{21} & I
\end{pmatrix}
\begin{pmatrix}
    \BigPsisca|_1 \\
    \BigPsisca|_2
\end{pmatrix}
=
\begin{pmatrix}
    \mathbb{T}_1\BigPsiinc|_1 \\
    \mathbb{T}_2\BigPsiinc|_2
\end{pmatrix}\,.
\eea
Solving the above equations gives
\bea
\label{eq:T_matrix_sc_1_sol_app}
\BigPsisca|_1 &=
\left(I-\mathbb{T}_1\mathbb{S}_{12}\mathbb{T}_2\mathbb{S}_{21}\right)^{-1}
\mathbb{T}_1\left(\BigPsiinc|_1+
                 \mathbb{S}_{12}\mathbb{T}_2\BigPsiinc|_2\right)\,,\\
\BigPsisca|_2 &=
\left(I-\mathbb{T}_2\mathbb{S}_{21}\mathbb{T}_1\mathbb{S}_{12}\right)^{-1}
\mathbb{T}_2\left(\BigPsiinc|_2+
                 \mathbb{S}_{21}\mathbb{T}_1\BigPsiinc|_1\right)\,.
\eea
The full solution sums all multiple-scattering paths originating at either sphere. For example, the first round trip $1\rightarrow2\rightarrow1$ contributes
$\mathbb T_1\mathbb S_{12}\mathbb T_2\mathbb S_{21}\mathbb T_1\BigPsiinc|_1$,
while the second round trip, $1\rightarrow2\rightarrow1\rightarrow2\rightarrow1$,
contributes
$(\mathbb T_1\mathbb S_{12}\mathbb T_2\mathbb S_{21})^2
\mathbb T_1\BigPsiinc|_1$.

For a homogeneous sphere $\calA$, rotational symmetry makes $\mathbb T_\calA$ diagonal in both $l$ and $m$, with the same eigenvalue for different $m$ at a given $l$. An incident partial wave
$j_l(k\abs{\vecx-\vecx_\calA}) \, Y_{lm}(\Omega_\calA)$
gives the exterior radial wave function
$R_{\text{out},l}(\abs{\vecx-\vecx_\calA})
=j_l(k\abs{\vecx-\vecx_\calA})
+(\mathbb{T}_\calA)_{lm,lm} \, h_l(k\abs{\vecx-\vecx_\calA})$. The interior radial wave function is proportional to $j_l(k_\calA\abs{\vecx-\vecx_\calA})$, where $k_\calA^2=k^2-m_{{\rm M},\calA}^2$. Matching the field and its radial derivative at the surface $\partial\calA$, where
$\abs{\vecx-\vecx_\calA}=R_\calA$, gives
\bea
(\mathbb T_\calA)_{lm,l'm'}=-\delta_{ll'}\delta_{mm'}\,
\frac{k_\calA j_l(kR_\calA)j_{l+1}(k_\calA R_\calA)-k j_l(k_\calA R_\calA)j_{l+1}(kR_\calA)}
     {k_\calA h_l(kR_\calA)j_{l+1}(k_\calA R_\calA)-k j_l(k_\calA R_\calA)h_{l+1}(kR_\calA)}\,,
\eea
where the diagonal term is the amplitude of
the single-sphere scattered wave $A_l$ given in Refs.~\cite{Gan:2025nlu,Bouley:2026frx}.

For $\abs{\vecx-\vecx_\calA}< \abs{\vecx_1 - \vecx_2}$, the outgoing partial wave about $\calB$ has a regular expansion about $\calA$. The spherical-wave addition theorem gives~\cite{gumerov2002computation}
\bea
h_{l'}(k\abs{\vecx-\vecx_\calB})Y_{l'm'}(\Omega_\calB) =\sum_{l=0}^{\infty}\sum_{m=-l}^{l}(\mathbb S_{\calA\calB})_{lm,l'm'}\,j_l(k\abs{\vecx-\vecx_\calA})Y_{lm}(\Omega_\calA).
\eea
The translation matrix is given by
\bea
(\mathbb S_{\calA\calB})_{lm,l'm'}
&=
4\pi\sum_L i^{l+L-l'}h_L(kr)\,
Y_{L,m'-m}\!\left(
\frac{\vecx_\calA-\vecx_\calB}{r}
\right)
\int\dd\Omega\,
Y^*_{l'm'}(\Omega)Y_{lm}(\Omega)Y_{L,m'-m}(\Omega)\\
&=
(-1)^{m'}\sqrt{4\pi(2l+1)(2l'+1)}\\
& \quad \quad \times \sum_L i^{l+L-l'}\sqrt{2L+1}\,h_L(kr)\,
Y_{L,m'-m}\!\left(
\frac{\vecx_\calA-\vecx_\calB}{r}
\right)
\begin{pmatrix}
l & L & l'\\
0 & 0 & 0
\end{pmatrix}
\begin{pmatrix}
l & L & l'\\
m & m'-m & -m'
\end{pmatrix}\,,
\eea
where $\vecx_\calA-\vecx_\calB$ points from sphere $\calB$ to sphere $\calA$.
The sum $\sum_L$ runs over $|l-l'|\leq L\leq l+l'$ with
$L\geq|m'-m|$ and $l+l'+L$ even. With the $z$-axis along $\vecx_2-\vecx_1$, the translation matrices $\mathbb S_{12}$ and $\mathbb S_{21}$ are diagonal in $m$, i.e., $(\mathbb S_{12})_{lm,l'm'} \propto \delta_{m m'}$. For the configuration used in \Fig{mono_twosphere} and
\Fig{sm_coupling_scan}, $\veck$ is parallel to $\vecx_2 - \vecx_1$, so the incident plane wave
excites only $m=0$ partial waves.
For oblique incidence, several independent $m$ sectors
generally contribute. With the T-matrices $\mathbb T_\calA$ and translation matrices $\mathbb S_{\calA\calB}$ in hand, we obtain the scattered-wave coefficients from \Eq{T_matrix_sc_1_sol_app}. The total field outside both spheres is
\bea
\label{eq:tmatrix_total_field}
\psi(\vecx)= \psiinc(\vecx)
+\sum_{l=0}^{\infty}\sum_{m=-l}^{l}(\BigPsisca|_1)_{lm}\,h_l(k\abs{\vecx-\vecx_1})Y_{lm}(\Omega_1) + \sum_{l=0}^{\infty}\sum_{m=-l}^{l}(\BigPsisca|_2)_{lm}\,h_l(k\abs{\vecx-\vecx_2})Y_{lm}(\Omega_2)\,.
\eea

With the total field in \Eq{tmatrix_total_field}, we calculate the force on sphere $\calA$ by integrating $\langle \tensorT \rangle$ over a closed surface $\calS_\calA$ in vacuum that encloses sphere $\calA$ alone. Specifically, we have
\bea
\label{eq:tmatrix_stress_force}
\vecF_\calA = -\oint_{\calS_\calA} \dd\vecS \cdot \langle \tensorT \rangle \,,
\qquad
\langle T_{ij} \rangle =
\frac{1}{2}\Re\!\left[(\partial_i\psi)^*\,\partial_j\psi\right]
+\frac{\delta_{ij}}{4}\left(k^2|\psi|^2-|\vecnabla\psi|^2\right)\,,
\eea
where $\langle T_{ij}\rangle$ is the time-averaged stress tensor in \Eq{scalar_stress_tensor}. Using the field equation, we find $\partial_j\langle T_{ji}\rangle=m_{\rm M}^2(\vecx)\,\partial_i\abs{\psi}^2/4$. Outside both spheres, the time-averaged stress tensor thus satisfies $\partial_j\langle T_{ji}\rangle=0$. Therefore, \Eq{tmatrix_stress_force} gives the same force for any surface in vacuum that encloses sphere $\calA$ and leaves sphere $\calB$ outside. For a homogeneous sphere $\calA$, Gauss's theorem then reduces the stress integral in
\Eq{tmatrix_stress_force} to
$\vecF_\calA=-(m_{{\rm M},\calA}^{2}R_\calA^{2}/4)
\int_{\partial\calA}\dd\Omega_\calA\,
\abs{\psi}^2\hat{\vecn}_\calA$,
where $\partial\calA$ denotes the surface of sphere $\calA$
and $\hat{\vecn}_\calA$ its outward unit normal. On $\partial\calA$, the coefficients of the total field in $Y_{lm}(\Omega_\calA)$ are
$R_{\text{out},l}(R_\calA)
(\BigPsiinc|_\calA
+\mathbb S_{\calA\calB}\BigPsisca|_\calB)_{lm}$.
Expressing the normal components in terms of $Y_{10}$
and $Y_{1,\pm1}$ and performing the angular integrals gives
\bea
\label{eq:tmatrix_force_z}
F_{\calA,z}
&=
-\frac{m_{{\rm M},\calA}^{2}R_\calA^{2}}{4}
\sum_{l=0}^{\infty}\sum_{m=-l}^{l}
\sum_{l'=l\pm1}
(-1)^m\sqrt{(2l+1)(2l'+1)}\\
&\quad\times
\begin{pmatrix}
l&1&l'\\
0&0&0
\end{pmatrix}
\begin{pmatrix}
l&1&l'\\
m&0&-m
\end{pmatrix}
R_{\text{out},l}(R_\calA)
R_{\text{out},l'}^{*}(R_\calA)\\
&\quad\times
\left(
\BigPsiinc|_\calA
+\mathbb S_{\calA\calB}\BigPsisca|_\calB
\right)_{lm}
\left(
\BigPsiinc|_\calA
+\mathbb S_{\calA\calB}\BigPsisca|_\calB
\right)_{l'm}^{*}\,,
\eea
and
\bea
\label{eq:tmatrix_force_transverse}
F_{\calA,x}\pm iF_{\calA,y}
&=
\pm\frac{m_{{\rm M},\calA}^{2}R_\calA^{2}}{4}
\sum_{l=0}^{\infty}\sum_{m=-l}^{l}
\sum_{l'=l\pm1}
(-1)^{m\pm1}\sqrt{2(2l+1)(2l'+1)}\\
&\quad\times
\begin{pmatrix}
l&1&l'\\
0&0&0
\end{pmatrix}
\begin{pmatrix}
l&1&l'\\
m&\pm1&-m\mp1
\end{pmatrix}
R_{\text{out},l}(R_\calA)
R_{\text{out},l'}^{*}(R_\calA)\\
&\quad\times
\left(
\BigPsiinc|_\calA
+\mathbb S_{\calA\calB}\BigPsisca|_\calB
\right)_{lm}
\left(
\BigPsiinc|_\calA
+\mathbb S_{\calA\calB}\BigPsisca|_\calB
\right)_{l',m\pm1}^{*}\,.
\eea
The sums include only $l'\geq0$,
with $|m|\leq l'$ in \Eq{tmatrix_force_z} and
$|m\pm1|\leq l'$ in \Eq{tmatrix_force_transverse}.
The force components refer to the common Cartesian axes
of the two local frames, with the $z$-axis along $\vecr$
and $\veck$ in the $xz$-plane, as specified above.
These expressions give the full force vector for any incidence
angle $\theta$, where $\cos \theta = \hat{\veck}\cdot\hat{\vecr}$.

\begin{figure}[t]
\label{fig:sm_two_sph_rotation}
\centering
\includegraphics[width=\textwidth]{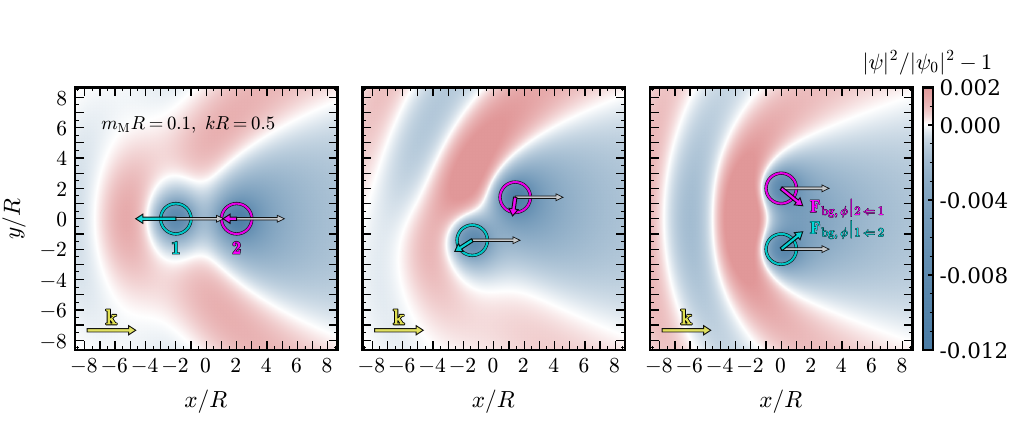}
\caption{Background-induced forces on two identical spheres separated by $r=4R$, with the line of centers at $0^\circ$, $45^\circ$, and $90^\circ$ to $\veck$. The colored arrows indicate $\Fbgphi{2\Leftarrow1}$ and $\Fbgphi{1\Leftarrow2}$, which remain non-reciprocal in all three configurations. The parameters follow the left panel of \Fig{mono_twosphere}, and the gray arrows show the isolated-sphere scattering forces $\Fsciso{1}$ and $\Fsciso{2}$.}
\end{figure}

The lattice simulation is another approach to solving for the field beyond the Born regime. We write the real field as $\phi(\vecx,t)=\Re[e^{-im_\phi t}\Tilde{\psi}(\vecx,t)]$, and its non-relativistic envelope $\Tilde{\psi}$ obeys
\bea
\label{eq:lattice_time_dependent_schrodinger}
i\partial_t\Tilde{\psi}(\vecx,t)
= -\frac{\nabla^2\Tilde{\psi}(\vecx,t)}{2m_\phi}
   +V_{\rm M}(\vecx,t)\,\Tilde{\psi}(\vecx,t)\,,
\eea
with a time-dependent matter potential $V_{\rm M}(\vecx,t) = s(t) \times \frac{\mM^2}{2m_\phi}\sum_{\calA=1,2}\Theta(R-\abs{\vecx-\vecx_\calA})$ for two identical spheres with $R_1 = R_2 = R$ and $m_{{\rm M},1} = m_{{\rm M},2} = m_{\rm M}$. The simulation starts with the incident plane wave, $\Tilde{\psi}(\vecx,0)=\abs{\psi_0}e^{ikx}$, with $\veck$ along a lattice axis. The potential is turned on by slowly increasing the factor $s(t)$ from 0 to 1 to avoid transient waves from an abrupt increase of the potential. We integrate the Schr\"odinger equation in \Eq{lattice_time_dependent_schrodinger} using the kick-drift-kick method. Each time step $\Delta t$ advances $\Tilde{\psi}$ through two potential half steps separated by a full step of free propagation. The update is
\bea
\Tilde{\psi}(t+\Delta t) =
\underbrace{e^{-i V_{\rm M}\Delta t/2}}_{\text{Kick}}\,
\,\, \underbrace{e^{i \frac{\nabla^2}{2 m_\phi} \Delta t}}_{\text{Drift}}\,
\,\, \underbrace{e^{-i V_{\rm M}\Delta t/2}}_{\text{Kick}}\,\Tilde{\psi}(t) \,.
\eea
The function $s(t)$ in $V_{\rm M}(t)$ is evaluated at $t+\Delta t / 4$ for the first kick and $t+3\Delta t/4$ for the second. After the first kick, a fast Fourier transform (FFT) takes $\tilde{\psi}$ to momentum space for the drift step, and an inverse FFT returns it to position space for the second kick. An absorbing layer near the outer boundary damps the outgoing scattered wave.
Once $s(t)$ reaches unity, we hold the potential fixed and continue evolving $\Tilde{\psi}$ until the transients have left the region around the spheres and the envelope is stationary there up to the overall phase factor $e^{-itk^2/(2m_\phi)}$. In the stationary stage, we compute the force $\vecF_\calA$ on each sphere by applying \Eq{tmatrix_stress_force} to the lattice field $\psi(\vecx)=e^{itk^2/(2m_\phi)}\,\Tilde{\psi}(\vecx,t)$.
Numerically, we discretize a cubic domain of side length $L = 50R$ using a uniform Cartesian grid of $N^3$ points, with $N = 500$.
We choose $\Delta t \sim 10^{-1} \times \min\{m_\phi / \mM^2,\,2 m_\phi / (N/L)^2\}$ to guarantee that the phases from the kick and drift in each step are much less than unity, where $(N/L)^2 / (2 m_\phi)$ is the kinetic term from the largest lattice momentum.
The time for $s(t)$ to increase from zero to unity is $2\times 2 m_\phi / k^2$, so the transient waves are suppressed by the mixing of the phases of waves scattered at different times. The simulation ends when the result of the field and the force converges by $\sim 1\%$.

The scattering force on an isolated sphere $\calA$ can be calculated analytically by weighting its differential cross section by the longitudinal momentum transfer,
\bea
\mathbf{F}_{\mathrm{sc}}^{\mathrm{iso}}|_\calA
= \Phi_\phi \mathbf{k} \int \mathrm{d}\Omega'\,
  (1-\hat{\mathbf{k}}\cdot\hat{\mathbf{k}}') \, 
  \frac{\mathrm{d}\sigma_{\calA,\phi}^{\mathrm{iso}}}{\mathrm{d}\Omega'}
= \frac{4\pi\Phi_\phi\mathbf{k}}{k^2}
  \sum_{l=0}^{\infty}(l+1)
  \abs{(\mathbb{T}_\calA)_{(l+1)0,\,(l+1)0}-(\mathbb{T}_\calA)_{l0,\,l0}}^2 \,,
\eea
where $\Phi_\phi = \abs{\psi_0}^2 k / 2$. The isolated-sphere diagonal elements are independent of $m$. The background-induced force $\Fbg{\calA\Leftarrow\calB}$ is the change in the force on sphere $\calA$ when sphere $\calB$ is added, i.e., $\Fbg{\calA\Leftarrow\calB}=\vecF_\calA-\Fsciso{\calA}$.

In \Fig{sm_coupling_scan}, we show the individual
background-induced forces and their sum for repulsive and
attractive couplings, using the same configuration with
$r=4R$ and $kR=0.5$ as in \Fig{mono_twosphere} of the main
text. Here, we vary $|\mM|R$ to examine how the forces change. For $|\mM|R < 1$, the Born approximation is valid, and
the force magnitudes scale as $|\vecF_{{\rm bg},\phi}| \propto (\mM^2\mathcal{V})^2/r^2$~\cite{Gan:2025nlu,VanTilburg:2024xib},
where $\mathcal{V}=4\pi R^3/3$ is the
volume of each sphere. For a repulsive potential with $\mM^2>0$, the field
is increasingly expelled from the spheres when
$\mM R\gtrsim1$. In the strongly screened regime, the forces approach their hard-sphere limits, while the Born prediction continues to grow as $|\vecF_{{\rm bg}, \phi, \,{\rm Born}}| \propto (\mM R)^4$. The resulting suppression relative to the Born prediction therefore scales as
$|\vecF_{{\rm bg}, \phi}|/|\vecF_{{\rm bg}, \phi, \,{\rm Born}}| \propto (\mM R)^{-4}$. This scaling is consistent with the single-sphere result:
each sphere's scattering amplitude saturates at strong
coupling, giving a suppression $\propto(\mM R)^{-2}$
relative to its Born value~\cite{Gan:2025nlu,Bouley:2026frx}. Nevertheless, the forces remain non-reciprocal and both point opposite to $\veck$.
As $\mM R$ increases, $|\Fbgphi{2\Leftarrow1}|$
overtakes $|\Fbgphi{1\Leftarrow2}|$,
consistent with the shadowing of the downstream sphere 2
by the upstream sphere 1. For an attractive potential with $\mM^2 < 0$, the background-induced forces at strong coupling and away from resonances are suppressed by a factor $\propto(|\mM|R)^{-4}$ relative
to the Born prediction, as in the
repulsive case. However, resonances can strongly enhance the forces.
The $s$-wave resonant features occur near
$|\mM|R=\pi/2, \, 3\pi/2, \, 5\pi/2, \cdots$, while additional peaks arise from higher partial waves. Across the coupling range shown, the force sum $\Fbgphi{2\Leftarrow1}+\Fbgphi{1\Leftarrow2}$ is generally
nonzero, demonstrating
non-reciprocity in both the perturbative and
non-perturbative regimes.

In \Fig{sm_two_sph_rotation}, we show T-matrix and lattice results for incidence angles $\theta=0^\circ$, $45^\circ$, and $90^\circ$ (left to right), using the same parameters, $r=4R$, $\mM R=0.1$, and $kR=0.5$, as in
\Fig{mono_twosphere} of the main text. In addition to its isolated-sphere scattering force $\Fsciso{\calA}$ along $\hat{\veck}$ (gray arrows), each sphere experiences a background-induced force due to the other sphere (colored arrows).
The two background-induced forces, $\Fbgphi{2\Leftarrow1}$ and $\Fbgphi{1\Leftarrow2}$, remain non-reciprocal in all three configurations. At $\theta=0^\circ$, both point opposite to $\hat{\veck}$ with different magnitudes. At $\theta=45^\circ$, they are neither equal in magnitude nor opposite in direction. At $\theta=90^\circ$, mirror symmetry between the two spheres makes the transverse components cancel, while the equal
longitudinal components add to a nonzero net force along $\hat{\veck}$.

\section{Ensemble Averages}\label{sm:ensemble}

In this section, we discuss background-induced potentials for more
realistic backgrounds with finite-width particle distributions in phase
space. We first consider quadratically coupled ULDM in a fully
virialized halo~\cite{VanTilburg:2024xib,Grossman:2025cov,Gan:2025nlu,Bouley:2026frx}.
We then examine background smearing for a neutrino
beam~\cite{Ghosh:2022nzo,Blas:2022ovz,Ghosh:2024qai},
using a Gaussian energy spectrum. In both cases, we plot the form
factors of the exchange-even and exchange-odd potentials defined in
\Eq{V_even_odd} of the main text, together with that of the directed
potential governing the physical force on test mass $2$ due to
source $1$. For simplicity, we consider point-like bodies in the Born regime. 

\begin{figure}[t!]
\label{fig:scalar_ensemble_contour}
\centering
\includegraphics[width=.91\textwidth]{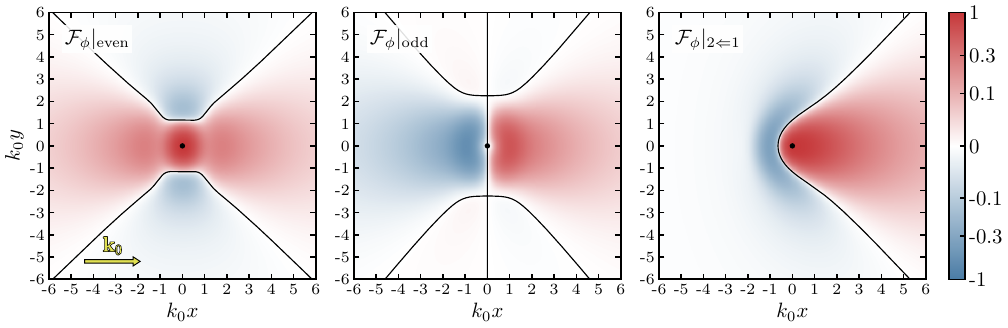}
\caption{Scalar potential form factors for point-like bodies in a BMB distribution with mean momentum $\veck_0$ along $+x$ and dispersion $\sigma_k \simeq k_0/\sqrt{2}$. The left panel shows the exchange-even form factor $\mathcal F_\phi|_{\rm even}$ obtained in Ref.~\cite{Grossman:2025cov}. Black curves indicate zero contours, and the dot marks the source position. All panels share the same signed asinh color scale.}
\end{figure}

We start with the quadratically coupled scalar obeying the BMB distribution $f_\phi(\veck) = n_\phi \, (2\pi/\sigma_k^2)^{3/2}\,e^{-(\veck-\veck_0)^2/(2\,\sigma_k^2)}$, which satisfies the normalization $\int \dbar^3 \veck \, f_\phi(\veck) = n_\phi$. In the standard halo model, $\sigma_k \simeq k_0/\sqrt{2}$~\cite{Baxter:2021pqo}. Combining the angular dependence of the boost with the propagation phase gives the solid-angle average $\sinh(kw/\sigma_k)/(kw/\sigma_k)$, where
$w^2=k_0^2/\sigma_k^2-\sigma_k^2r^2-2i\veck_0\cdot\vecr$.
The radial Gaussian integral then gives
\begin{equation}
\label{eq:ensemble_scalar}
\begin{aligned}
\mathcal{F}_\phi|_{2\Leftarrow1}(\vecr)
={}&\frac{e^{-k_0^2/(2\sigma_k^2)}}{2}\Re\!\Bigg\{
 \frac{i\sigma_k r+w}{w}\,
 e^{(i\sigma_k r+w)^2/2}
 \operatorname{erfc}\!\left(
 -\frac{i\sigma_k r+w}{\sqrt{2}}
 \right)\\[-1pt]
&\hspace{5.9em}-
 \frac{i\sigma_k r-w}{w}\,
 e^{(i\sigma_k r-w)^2/2}
 \operatorname{erfc}\!\left(
 -\frac{i\sigma_k r-w}{\sqrt{2}}
 \right)
\Bigg\},
\end{aligned}
\end{equation}
where $\operatorname{erfc}$ is the complementary error function from the above radial Gaussian integral. Even though $w$ in \Eq{ensemble_scalar} seems to have two branches, one can verify that \Eq{ensemble_scalar} is independent of the choice of square root for $w$. When $2$ is downstream of $1$~(forward direction, $\hat{\veck}_0 \cdot \hat{\vecr} = +1$), or upstream of $1$~(backward direction, $\hat{\veck}_0 \cdot \hat{\vecr} = - 1$), \Eq{ensemble_scalar} reduces to the analytical results given in Ref.~\cite{Gan:2025nlu}, while symmetrized form factors $\mathcal{F}_\phi|_{\rm even}$ in the forward and backward directions have the same analytical form as the one in Ref.~\cite{Grossman:2025cov}. For the BMB distribution with a nonzero wind~($k_0 > 0$), the form factor falls asymptotically as
$\mathcal{F}_\phi|_{2\Leftarrow1}\propto(k_0r)^{-2}$ in all directions. In the isotropic limit ($k_0=0$), it instead
reduces to $e^{-2\sigma_k^2r^2}$. The Solar System's motion
relative to the Galactic halo makes the BMB distribution
with a nonzero wind more realistic for terrestrial experiments.

In \Fig{scalar_ensemble_contour}, we show the exchange-even, exchange-odd, and directed form factors for a nonzero ULDM wind. The left panel corresponds to the even potential of Ref.~\cite{Grossman:2025cov}, the middle panel to the exchange-odd contribution omitted there, and the right panel to the directed potential governing the force on the test mass $2$ due to source $1$. \Fig{scalar_ensemble_contour} shows that the forward form factor is larger in magnitude than the backward one. For bodies 1 and 2 aligned as in \Fig{mono_twosphere}, the force ratio in the large-distance limit satisfies
\bea
\label{eq:force_ratio_scalar_supp}
\vecr\equiv\vecx_2-\vecx_1\parallel\hat{\veck}_0:\quad\quad \frac{\Fbgphi{2\Leftarrow1}\cdot\hat{\vecr}}
     {\Fbgphi{1\Leftarrow2}\cdot\hat{\vecr}}
\simeq
- \frac{\mathcal{F}_\phi|_{2\Leftarrow1}(\vecr)}
     {\mathcal{F}_\phi|_{1\Leftarrow2}(\vecr)}
\simeq +41 \quad \quad \quad (k_0 r \gg 1).
\eea
This implies $\Fbgphi{2\Leftarrow1}+\Fbgphi{1\Leftarrow2}\neq\mathbf{0}$, showing that Newton's third law remains strongly violated within the pair after ensemble averaging, as in the monochromatic case. Moreover, the ``$+$'' sign in \Eq{force_ratio_scalar_supp} indicates that the two background-induced forces point in the same direction.

For simplicity, we assume a collimated beam propagating along $\hat{\veck}_0$ and denote its differential number flux by $\dd\Phi_\nu/\dd E_\nu$, where $E_\nu$ is the neutrino energy. As an example, we discuss negative-helicity neutrinos, whose left-chiral coupling remains unsuppressed in the ultra-relativistic limit, as reflected in \Eq{Pi_R_nu}. The same discussion also applies to positive-helicity ultra-relativistic anti-neutrinos through \Eq{antineutrino_neutrino}, such as those from a reactor. The ensemble-averaged form factor is
\begin{equation}
\label{eq:ensemble_neutrino}
\mathcal F_\nu\big|_{2\Leftarrow1}(\vecr)
 = \big\langle \calD_\nu\big|_{2\Leftarrow1} \big\rangle_{E_\nu} = \frac{1}{\rho_\nu}\displaystyle\int_0^\infty\dd E_\nu\,
E_\nu\,\frac{\dd\Phi_\nu}{\dd E_\nu}\,
\calD_\nu\big|_{2\Leftarrow1}(E_\nu,\vecr).
\end{equation}
$\rho_\nu = \int_0^\infty \dd E_\nu\, E_\nu\, \dd\Phi_\nu /\dd E_\nu$ is the energy density of the neutrino beam, and it is equal to
the neutrino energy flux in the ultra-relativistic limit. In the integration in \Eq{ensemble_neutrino}, the extra weight $E_\nu$ originates from $\Cnu \propto E_\nu\Phi_\nu$ in \Eq{directednu}, and $\langle \cdots \rangle_{E_\nu}$ denotes the average over neutrino energies with energy-flux weight $E_\nu\,\dd\Phi_\nu$. The averaged potential is
\bea
\label{eq:Vbg_nu_ensemble}
\Vnu{2\Leftarrow1}=-\frac{\calC_\nu}{r}\,
\mathcal F_\nu\big|_{2\Leftarrow1}, \quad \quad \text{where
\,\, $\calC_\nu = \frac{\rho_\nu \, \GF^2 \, g_{{\rm W}, 1} \, g_{{\rm W}, 2}}{\pi}$.}
\eea
We obtain $\calC_\nu$ in \Eq{Vbg_nu_ensemble} from the monochromatic expression in \Eq{directednu} by replacing the energy density $E_\nu \Phi_\nu$ with the total beam energy density $\rho_\nu$. Averaging the forward and backward form factors reproduces the exchange-even result of Ref.~\cite{Ghosh:2022nzo}.

\begin{figure}[t!]
\label{fig:neutrino_ensemble_contour}
\centering
\includegraphics[width=.91\textwidth]{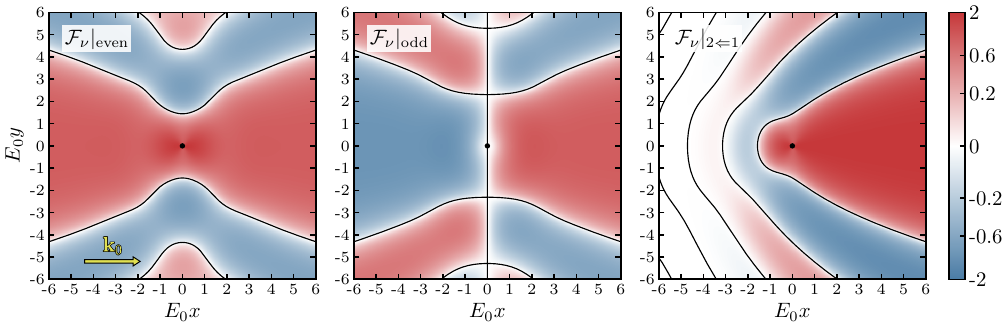}
\caption{Neutrino potential form factors for point-like bodies in a collimated, negative-helicity beam in the ultra-relativistic limit. The flux spectrum is $\dd\Phi_\nu/\dd E_\nu \propto e^{-(E_\nu -E_0)^2/(2\sigma_E^2)}$ with $\sigma_E/E_0=0.3$. The left panel shows the energy-averaged form factor $\mathcal{F}_{\nu}|_{\rm even}$ of
the exchange-even neutrino potential in Refs.~\cite{Ghosh:2022nzo,Blas:2022ovz,Ghosh:2024qai}.
The middle and right panels correspond to the omitted
exchange-odd contribution and the directed potential governing
the force on test mass $2$ due to source $1$, respectively. Plot conventions follow Fig.~\ref{fig:scalar_ensemble_contour}. All panels share the same signed asinh color scale.}
\end{figure}

\Fig{neutrino_ensemble_contour} shows the exchange-even,
exchange-odd, and directed form factors for a collimated beam with a Gaussian spectrum. Here we choose a specific Gaussian flux spectrum, $\dd\Phi_\nu/\dd E_\nu \propto e^{-(E_\nu -E_0)^2/(2\sigma_E^2)}$ with $\sigma_E/E_0=0.3$. The left panel corresponds to the even potential obtained in Refs.~\cite{Ghosh:2022nzo,Blas:2022ovz,Ghosh:2024qai}, while the middle and right panels correspond to the omitted exchange-odd contribution and the directed potential governing the force on test mass $2$ due to source $1$, respectively. In \Fig{neutrino_ensemble_contour}, we find that when test mass $2$ lies downstream of source $1$~(forward direction, $\hat{\veck}_0 \cdot \hat{\vecr} = +1$), the directed form factor $\mathcal F_\nu|_{2\Leftarrow1} \simeq 2$ at all separations because the phase vanishes at every energy. When $2$ lies upstream of body $1$~(backward direction, $\hat{\veck}_0 \cdot \hat{\vecr} = - 1$), the directed form factor becomes $\langle\sin(2E_\nu r)/(E_\nu r)\rangle_{E_\nu}$,
exhibiting damped oscillations before approaching a positive
$(E_0r)^{-2}$ tail for the Gaussian spectrum used here. For bodies 1 and 2 aligned as in \Fig{mono_twosphere}, the force ratio in the large-distance limit satisfies
\bea
\label{eq:force_ratio_neutrino_supp}
\vecr\equiv\vecx_2-\vecx_1\parallel\hat{\veck}_0:\quad\quad
\frac{\vecF_{{\rm bg},\nu}|_{2\Leftarrow1}\cdot\hat{\vecr}}
     {\vecF_{{\rm bg},\nu}|_{1\Leftarrow2}\cdot\hat{\vecr}}
\propto - (E_0 r)^2 \quad \quad \quad (E_0 r\gg 1).
\eea
\enlargethispage{\baselineskip}
This implies that Newton's third law remains strongly violated. Comparing \Eq{force_ratio_neutrino_supp} with \Eq{force_ratio_scalar_supp}, we find stronger non-reciprocity for ultra-relativistic neutrinos because helicity conservation suppresses the leading backward response while energy averaging preserves forward coherence. In a more realistic situation, the neutrino beam has a small angular spread~\cite{Blas:2022ovz}. For a monochromatic neutrino beam with a narrow Gaussian angular distribution of opening angle $\delta\theta$, the downstream form factor falls as $(E_\nu r)^{-2}$ for $r\gg2/[E_\nu(\delta\theta)^2]$. Angular averaging can therefore weaken the downstream response and reduce the forward--backward force asymmetry at large separations. Even so, the background-induced forces still remain non-reciprocal.

\end{document}